\documentclass[11pt,letterpaper]{article}

\usepackage[T1]{fontenc}
\usepackage{lmodern}
\usepackage[margin=1in]{geometry}
\usepackage{microtype}
\usepackage{amsmath,amssymb,amsthm}
\usepackage{tikz}
\usepackage[font=small,labelfont=bf]{caption}
\usepackage[hidelinks]{hyperref}

\newtheorem{theorem}{Theorem}
\newtheorem{lemma}[theorem]{Lemma}

\title{Guillotine Cuts for Rectangle Packings and Independent Sets}
\author{Rishikesh Gajjala\\[-1pt]\small Pramaana Labs
  \and Rajiv Raman\\[-1pt]\small IIIT-Delhi
  \and Saurabh Ray\\[-1pt]\small NYU Abu Dhabi}
\date{}
\hypersetup{
  pdftitle={Guillotine Cuts for Rectangle Packings and Independent Sets},
  pdfauthor={Rishikesh Gajjala, Rajiv Raman, Saurabh Ray},
  pdfkeywords={guillotine cuts, rectangle packings, maximum independent set of rectangles,
    approximation algorithms, iterated logarithm}
}

\definecolor{ink}{HTML}{1F3A5F}
\definecolor{blueedge}{HTML}{2E6DA4}
\definecolor{bluefill}{HTML}{CDDFF0}
\definecolor{cut}{HTML}{AC3B30}
\definecolor{algtan}{HTML}{DED5BB}
\colorlet{algblue}{blueedge}
\colorlet{algred}{cut}

\newcommand{\OPT}{\mathrm{OPT}}
\newcommand{\Solve}{\text{\normalfont\scshape Solve}}
\newcommand{\Stop}{\text{\normalfont\scshape Stop}}
\newcommand{\F}{\mathcal F}

\newcommand{\step}[1]{\par\smallskip\noindent\textit{#1.}\enspace}
\newcommand{\fig}[2]{\captionof{figure}{#2}\label{#1}}
\newsavebox{\figurebox}
\newenvironment{fitfigure}
  {\begin{lrbox}{\figurebox}}
  {\end{lrbox}%
   \ifdim\wd\figurebox>\linewidth
     \resizebox{\linewidth}{!}{\usebox{\figurebox}}%
   \else
     \usebox{\figurebox}%
   \fi}
\tikzset{target/.style={draw=blueedge,fill=bluefill},container/.style={draw=ink},
  slice/.style={draw=cut,dashed,thick}}

\begin{document}
\maketitle

\begin{abstract}
Given a packing of $n$ axis-parallel rectangles, how many can we
always separate by horizontal and vertical guillotine cuts?
We show that the worst-case size of a largest guillotine-separable
subfamily is $\Theta(n/\log^* n)$. For every fixed $\varepsilon>0$, we also give a simple polynomial-time
$(2+\varepsilon)$-approximation for maximum independent set of rectangles matching the current state of the art.
\end{abstract}

\section{Introduction}\label{sec:intro}

A guillotine cut crosses a rectangular piece from side to side along
a horizontal or vertical line. We call a family of axis-parallel
rectangles with pairwise disjoint interiors a packing. A sequence
of guillotine cuts separates a subfamily if it leaves its rectangles
intact in distinct pieces. Guillotine cuts arise in cutting-stock problems and also
define a restricted class of solutions for maximum independent set
of rectangles. In that problem, we are given a family of axis-parallel
rectangles that may overlap, and we seek a largest subfamily with
pairwise disjoint interiors.

Pach and Tardos proved that $\Omega(n/\log n)$ rectangles of any packing of $n$ rectangles can always
be separated~\cite{pt}. Abed, Chalermsook, Correa, Karrenbauer,
P\'erez-Lantero, Soto, and Wiese gave a constant-fraction guarantee
for squares of arbitrary sizes and an asymptotically tight $1/2$
guarantee for congruent squares~\cite{abed}. They conjectured that a constant
fraction could always be separated for general axis-parallel
rectangles as well~\cite[Conjecture~1.1]{abed}.
Khan and Pittu~\cite{kp} pointed out gaps in the proofs for squares
and established the fraction $1/40$, later improved to
$9/256$~\cite{ckouz} and to $0.1346$~\cite{bkkk}. Khan and Pittu also
refuted the conjecture for cut sequences with $o(\log\log n)$ stages,
that is, rounds of parallel cuts in alternating directions, and
showed that two stages always separate an $\Omega(1/\log n)$
fraction~\cite{kp}.

\subsection{Our results}
\step{Tight bounds for guillotine separation}
We prove that the minimum possible size of a largest separable
subfamily of an $n$-rectangle packing is $\Theta(n/\log^* n)$.
A simple dynamic program finds a largest guillotine-separable
subfamily of a given rectangle family~\cite[Section~4]{abed}.
Applying our lower bound to an optimal independent set gives an
$O(\log^*\OPT)$-approximation for maximum independent set of
rectangles, where $\OPT\ge2$ is the optimum size.
The upper-bound examples show that this ratio is tight up to a
constant factor.

\step{A polynomial-time $(2+\varepsilon)$-approximation}
Maximum independent set of rectangles admits an
$O(\log\log n)$-approximation~\cite{cc} and quasipolynomial-time
approximation schemes~\cite{aw,ce}.
Mitchell gave the first polynomial-time constant-factor approximation~\cite{mitchell}. His recursion
splits a subproblem by a cut made of $O(1)$ axis-parallel segments, and its
subproblems are rectangles with clipped corners.
G\'alvez, Khan, Mari, M\"omke, Pittu, and Wiese achieved a factor of
$3$~\cite{galvez3} and then $2+\varepsilon$ by using polygonal fences. Their partition lemma bounds
the number of sides of both child polygons at every recursive
step~\cite{galvez}.

We match their ratio in polynomial time for each fixed $\varepsilon>0$ with a  modification of the usual guillotine
dynamic program  that uses two known results as black boxes. Every split is one straight horizontal or vertical cut,
so four side coordinates describe every subproblem. The modification is
at the leaves, where we allow a packing of polylogarithmic size.
Section~\ref{sec:algorithm} describes the algorithm. We reduce each leaf
problem to a small list of candidate rectangles using the grouping result
of Grandoni, Kratsch, and Wiese and apply the approximation scheme of
Adamaszek and Wiese to that list~\cite{gkw,aw}. The running time is
$n^{O(\varepsilon^{-8})}$ for $0<\varepsilon\le1$. The same ratio holds in
polynomial time for positive weights whose largest-to-smallest ratio is
bounded by a fixed constant (Section~\ref{sec:weighted}).

\section{Preliminaries}

In this paper, all rectangles are closed and axis-parallel and have
positive area. A \emph{packing} is a family of rectangles with pairwise
disjoint interiors. Rectangles in a packing may share boundary points.
A \emph{subpacking} is a subfamily of a packing.

\step{Cutting trees}
A \emph{sheet} is an axis-parallel rectangle that contains the input
rectangles. A \emph{guillotine cut} divides a rectangle into two
rectangles by a horizontal or vertical segment spanning its full
width or height. A \emph{cutting tree} is the rooted binary tree
obtained by applying such cuts starting from the sheet. We call
the rectangle at a node its \emph{piece} or \emph{cell}. The root
represents the sheet, and the children of an internal node
represent the two rectangles on either side of its cut.
A \emph{tiling} of the sheet is a packing whose union is the sheet; its members are also called cells. In particular, the leaf cells of a cutting tree
form a tiling. The positive-area intersection of a rectangle with a
cell is the rectangle's \emph{fragment} in that cell.

A subfamily of the input rectangles is \emph{separable} if some
cutting tree avoids the interiors of its members and places them
in distinct leaf cells.

\begin{center}\begin{minipage}{\linewidth}\centering
\begin{fitfigure}
\begin{tikzpicture}[x=1cm,y=.84cm,font=\small]
  \newcommand{\drawsheetexample}{%
    \draw[container] (0,0) rectangle (5.7,3.2);
    \draw[target] (.62,.42) rectangle (1.90,1.29);
    \draw[target] (.85,2.02) rectangle (2.08,2.82);
    \draw[target] (3.73,1.66) rectangle (5.03,2.48);
    \node at (1.26,.85) {$R_2$};
    \node at (1.46,2.42) {$R_1$};
    \node at (4.38,2.07) {$R_3$};%
  }
  \node[above] at (2.85,3.29) {Input packing};
  \drawsheetexample
  \node[text=ink] at (5.29,2.86) {$S$};
  \draw[draw=black!65,fill=black!12] (2.25,.47) rectangle (3.44,1.11);
  \node at (2.85,.79) {$R$};
  \begin{scope}[xshift=6.5cm]
    \node[above] at (2.85,3.29) {Leaf cells};
    \drawsheetexample
    \fill[black!12] (2.25,.47) rectangle (2.85,1.11);
    \fill[black!26] (2.85,.47) rectangle (3.44,1.11);
    \draw[black!65] (2.25,.47) rectangle (3.44,1.11);
    \draw[slice] (2.85,0) -- (2.85,3.2);
    \draw[slice] (0,1.66) -- (2.85,1.66);
    \node[text=ink] at (.42,2.85) {$Q_1$};
    \node[text=ink] at (.42,.28) {$Q_2$};
    \node[text=ink] at (5.29,2.86) {$Q_3$};
  \end{scope}
\end{tikzpicture}
\end{fitfigure}
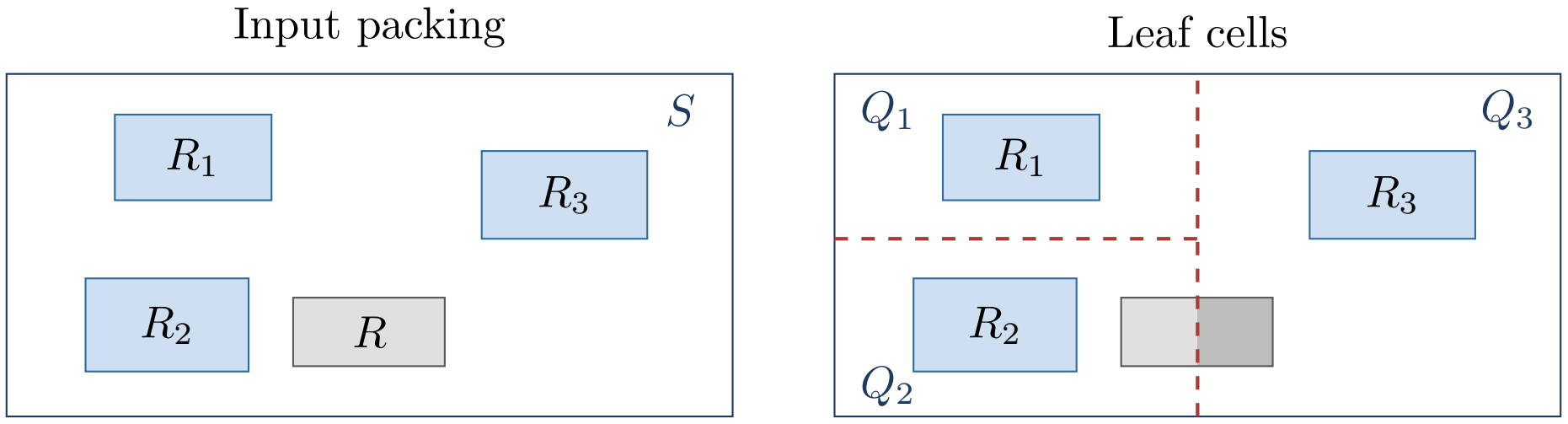
\fig{fig:cutting-tree}{A vertical cut divides the sheet $S$. A horizontal cut divides its left piece. The leaves $Q_1,Q_2,Q_3$ tile the sheet and separately contain $R_1,R_2,R_3$. The vertical cut crosses $R$, giving it two leaf fragments.}
\end{minipage}\end{center}

The blue rectangles in Figure~\ref{fig:cutting-tree} form a separable
subfamily. For a packing $\F$, we write $g(\F)$ for the maximum size
of a separable subfamily, with $g(\varnothing)=0$. We write $f(n)$
for the minimum of $g(\F)$ over all packings of size $n$.
We write $\ln x$ for the natural logarithm and use
$\log x=\max\{1,\ln x\}$ for $x>0$. A logarithm with an explicit base
$\log_b x$ has its usual meaning. For $x\ge1$, $\log^*x$ is the number
of applications of $\ln$ needed to reduce $x$ to at most $1$.

\subsection{Coordinate normalization}\label{sec:coordinates}
For $n$ input rectangles, we rank the $2n$ side coordinates on each
axis. At ties we rank ends before starts, where right and top sides
are ends and left and bottom sides are starts. Break ties within each class arbitrarily. This preserves every
comparison of the form $\text{end}\le\text{start}$, so two rectangles
have intersecting interiors exactly when their ranked images do.
In particular, a boundary contact can become a gap without changing
the disjointness of the interiors (Figure~\ref{fig:coordinate-ranks}).

\begin{center}\begin{minipage}{\linewidth}\centering
\begin{fitfigure}
\begin{tikzpicture}[x=.9cm,y=.48cm,font=\small]
  \node[above] at (2.5,4.2) {Original coordinates};
  \draw[target] (1,1) rectangle (2,3);
  \draw[target] (2,2) rectangle (4,4);
  \node at (1.5,2) {$A$};
  \node at (3,3) {$B$};
  \draw[draw=cut,thick] (2,2) -- (2,3);
  \draw[ink,->] (.6,.55) -- (4.4,.55) node[right] {$x$};
  \foreach \xx in {1,2,4}
    \draw[ink] (\xx,.63) -- (\xx,.47) node[below] {$\xx$};
  \node at (5.3,2.45) {$\longrightarrow$};
  \begin{scope}[xshift=5.45cm]
    \node[above] at (2.5,4.2) {Ranked coordinates};
    \draw[target] (1,1) rectangle (2,3);
    \draw[target] (3,2) rectangle (4,4);
    \node at (1.5,2) {$A$};
    \node at (3.5,3) {$B$};
    \draw[ink,->] (.6,.55) -- (4.4,.55) node[right] {$x$};
    \foreach \xx in {1,2,3,4}
      \draw[ink] (\xx,.63) -- (\xx,.47) node[below] {$\xx$};
  \end{scope}
\end{tikzpicture}
\end{fitfigure}
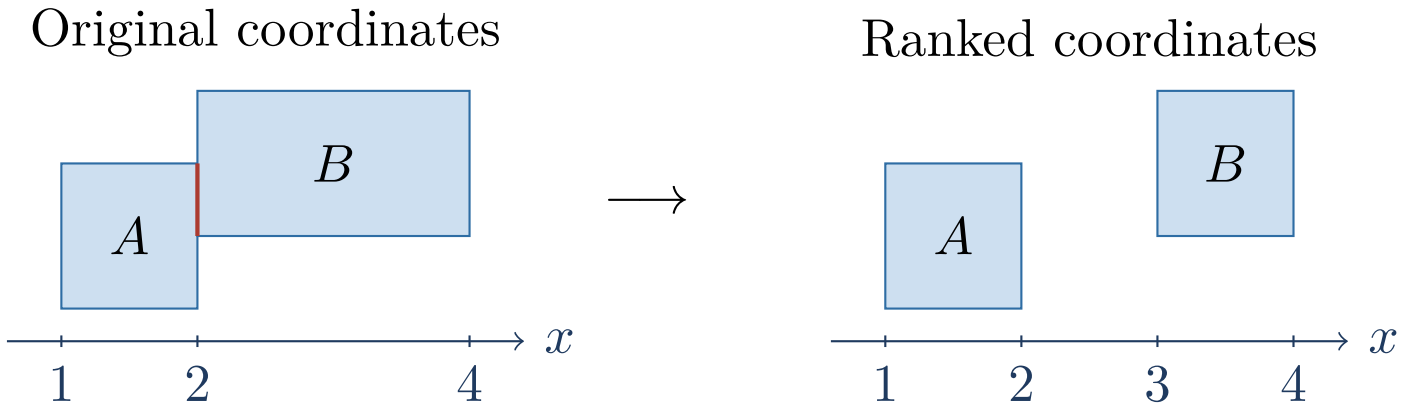
\fig{fig:coordinate-ranks}{The right side of $A$ and the left side of $B$ have the same original $x$-coordinate. The right side receives rank $2$, and the left side receives rank $3$. The interiors are disjoint in both representations.}
\end{minipage}\end{center}

To see that ranking also preserves separability, we consider a
cutting tree for a chosen subfamily and skip the cuts with no chosen
rectangle on one side. At every remaining cut, the largest end
coordinate of a chosen rectangle on the lower-coordinate side is
at most the smallest start coordinate on the other side. This
comparison is preserved in both directions, so we can realize
the same sequence of splits before and after ranking.
We may therefore assume that the side coordinates on each axis
are distinct integers in $\{1,\ldots,2n\}$. Auxiliary cuts and
constructions may use other coordinates.

\subsection{Restriction, composition, and cut perturbation}
For a rectangle $Q$ contained in the sheet of a cutting tree,
we define the \emph{restriction} to $Q$ by intersecting every piece
with $Q$, removing zero-area intersections, and contracting every
node with just one surviving child. Every remaining cut spans its
new piece. The restriction separates the rectangles contained
in $Q$ that the original tree separates. To \emph{compose} a cutting
tree with a tree on one of its leaf cells, we identify that leaf
with the root of the second tree. We can do this independently
in different leaves.

The next lemma lets us choose distinct cut coordinates while
preserving the cuts that cross each rectangle.

\begin{lemma}[Perturbing cut coordinates]\label{l:cut-gp}
Suppose the input rectangles have distinct side coordinates on each axis
and lie in the interior of the sheet. We can perturb any cutting tree
so that the vertical cuts have distinct $x$-coordinates and the
horizontal cuts have distinct $y$-coordinates. Each cut coordinate
differs from every input side coordinate on its axis, and every cell
meets the same input rectangles in positive area as before.
\end{lemma}

\begin{proof}
On each axis we choose distinct new coordinates for the cuts, close
enough to their original positions to preserve every strict comparison
with another cut, a sheet side, or an input side. If a cut coordinate
equals an input side coordinate, we choose the new coordinate on the
exterior side of that rectangle. At most one input side specifies
a direction for each original coordinate. Each cut stays strictly
between the parallel sides of its piece, so the new coordinates
define a cutting tree with the same underlying tree.

On each axis, two projections overlap in their interiors exactly when
each start precedes the other projection's end. For a cell and an
input rectangle, all strict comparisons persist. If a cell side
touches the opposite side of the input rectangle, the perturbation
moves the cell side away from the rectangle. Thus the same pairs of
cells and input rectangles have positive-area intersections. A cut
crosses the interior of an input rectangle exactly when both children
meet it in positive area, so the perturbation also preserves these
crossings.
\end{proof}

\section{Lower bound}\label{sec:lower}

We show that every packing of $n\ge2$ rectangles has a separable
subfamily of size $\Omega(n/\log^* n)$. We first gather many input
rectangles into pairwise interior-disjoint rectangular containers.
Within each container the rectangles are separable by vertical
cuts. We then tile the sheet and show how to separate the
retained rectangles within each cell with a bounded loss. We use
this local guarantee to repeatedly increase the minimum number of
rectangles per container while controlling how many we discard.
Finally, we bound the number of steps and combine the estimates
on discards and on the final collection to obtain the lower bound.

\subsection{Initialization}
Let $\F$ be the input packing of $n$ rectangles in the interior of a sheet,
and put $G=g(\F)$. A \emph{row} is a family with pairwise disjoint open
$x$-projections, so vertical cuts separate it. A \emph{box} is the bounding
rectangle of a nonempty row of input rectangles, its \emph{targets}.
Its \emph{load} is the number of targets. A \emph{box system} consists of
boxes with pairwise disjoint interiors. It is a \emph{$k$-system} if each
box has load at least $k$.
The empty collection qualifies. Distinct boxes have disjoint target sets and,
by coordinate normalization, distinct side coordinates on each axis.

\begin{theorem}[Berman, DasGupta, and Muthukrishnan {\cite[Theorems 2.1 and 2.2]{bdm}}]\label{f:bsp}
For a packing of $s\ge1$ rectangles there is a cutting tree with at most $3s-1$ leaves, each meeting at most one rectangle in positive area. For a tiling by $s$ rectangles, there is a cutting tree with at most $2s-1$ leaves, each contained in one tile.
\end{theorem}

\begin{lemma}[Initialization]\label{l:init}
For every integer $K\ge1$, after a possible exchange of axes, there
is a box system with at least $K$ targets per box and at least
$\alpha n-O(KG)$ targets in total, where $\alpha=1/192$.
\end{lemma}
\begin{proof}
\def\initA{2/4/5/12,8/6/12/9,14/5/18/10,30/2/34/11,36/3/40/8}
\def\initFiveFragments{22/1/26/13}
\def\initC{1/27/6/34,7/31/11/40,16/32/19/35,23/30/25/37}
\def\initD{28/25/31/36,33/26/35/33,38/28/41/39,43/29/46/38}
\def\initFourFragments{4/41/9/46}
\def\initUncutRect{13/43/17/44}
\def\initTopBarRect{21/42/24/45}
\def\initBridge{44/7/45/21}
\def\initB{3/16/10/20,15/18/20/19,32/17/37/24,39/15/42/23}
\def\initBWall{27/14/29/22}
\def\initOtherCuts{6.766/0.5/6.766/7.4992,13.2552/0.5/13.2552/7.4992,19.4354/0.5/19.4354/7.4992,
  27.6787/0.5/27.6787/7.4992,19.4354/2.8/27.6787/2.8,19.4354/4.35/27.6787/4.35,
  19.4354/5.9/27.6787/5.9,34.6189/0.5/34.6189/7.4992,42.1784/0.5/42.1784/7.4992,
  42.5164/7.4992/42.5164/18.6356,0.5/13.4102/42.5164/13.4102,6.7723/7.4992/6.7723/13.4102,
  13.263/7.4992/13.263/13.4102,19.4481/7.4992/19.4481/13.4102,27.6811/7.4992/27.6811/13.4102,
  34.6225/7.4992/34.6225/13.4102,12.4564/13.4102/12.4564/18.6356,23.4588/13.4102/23.4588/18.6356,
  30.6496/13.4102/30.6496/18.6356,37.879/13.4102/37.879/18.6356,27.4925/18.6356/27.4925/46.5,
  0.5/24.8726/27.4925/24.8726,12.4887/18.6356/12.4887/24.8726,23.4704/18.6356/23.4704/24.8726,
  6.4905/24.8726/6.4905/32.77,13.6344/24.8726/13.6344/32.77,21.012/24.8726/21.012/32.77,
  0.5/41.9/27.4925/41.9,6.5095/32.77/6.5095/41.9,0.5/39.6/6.5095/39.6,
  13.6578/32.77/13.6578/41.9,6.5095/40.5/13.6578/40.5,21.0688/32.77/21.0688/41.9,
  10.4584/41.9/10.4584/42.8,10.4812/42.8/10.4812/46.5,19.1294/42.8/19.1294/46.5,
  27.4925/24.6075/46.5/24.6075,30.6769/18.6356/30.6769/24.6075,37.9055/18.6356/37.9055/24.6075,
  42.6726/18.6356/42.6726/24.6075,31.7423/24.6075/31.7423/31.1348,37.1004/24.6075/37.1004/31.1348,
  42.2988/24.6075/42.2988/31.1348,31.7822/31.1348/31.7822/46.5,37.1421/31.1348/37.1421/46.5,
  42.3203/31.1348/42.3203/46.5}
\def\initSampledBars{0.5/7.4992/46.5/7.4992,0.5/18.6356/46.5/18.6356,0.5/32.77/27.4925/32.77,
  27.4925/31.1348/46.5/31.1348}
\def\initUnselectedBar{0.5/42.8/27.4925/42.8}
\def\initMarkedBars{0.5/7.4992/46.5/7.4992,0.5/32.77/27.4925/32.77,27.4925/31.1348/46.5/31.1348}
\def\initUnmarkedBar{0.5/18.6356/46.5/18.6356}
\newcommand{\drawinitgrid}{%
  \foreach \tick in {1,...,46}
    \draw[black!14,line width=.14pt] (\tick,.5)--(\tick,46.5)
                                    (.5,\tick)--(46.5,\tick);
  \draw[container] (.5,.5) rectangle (46.5,46.5);%
}
\newcommand{\drawinitrow}[2]{%
  \foreach \xl/\yb/\xr/\yt in #2
    \draw[#1] (\xl,\yb) rectangle (\xr,\yt);%
}
\newcommand{\drawinitcuts}[2]{%
  \foreach \xa/\ya/\xb/\yb in #2
    \draw[#1] (\xa,\ya)--(\xb,\yb);%
}
\newcommand{\drawinitFzero}[1]{%
  \drawinitrow{#1}{\initA}
  \drawinitrow{#1}{\initB}
  \drawinitrow{#1}{\initBWall}
  \drawinitrow{#1}{\initC}
  \drawinitrow{#1}{\initD}
  \drawinitrow{#1}{\initTopBarRect}
  \drawinitrow{#1}{\initBridge}%
}
By Theorem~\ref{f:bsp} and Lemma~\ref{l:cut-gp}, there is a perturbed cutting tree $T$ with at
most $3n-1$ leaf fragments. If $u$ rectangles have at most three fragments, then
$u+4(n-u)\le3n-1$. Thus $u\ge n/3$. Each of these rectangles is cut at most twice, and at most
$G$ are uncut since the uncut rectangles are separated. After exchanging axes, a family $\F_0$
of at least $(n/3-G)/2$ receives a horizontal first cut. The first cut segment crossing each
such rectangle is its \emph{bar} (Figures~\ref{fig:init-packing} and~\ref{fig:init-bars}).
Rectangles on the same bar form a row.

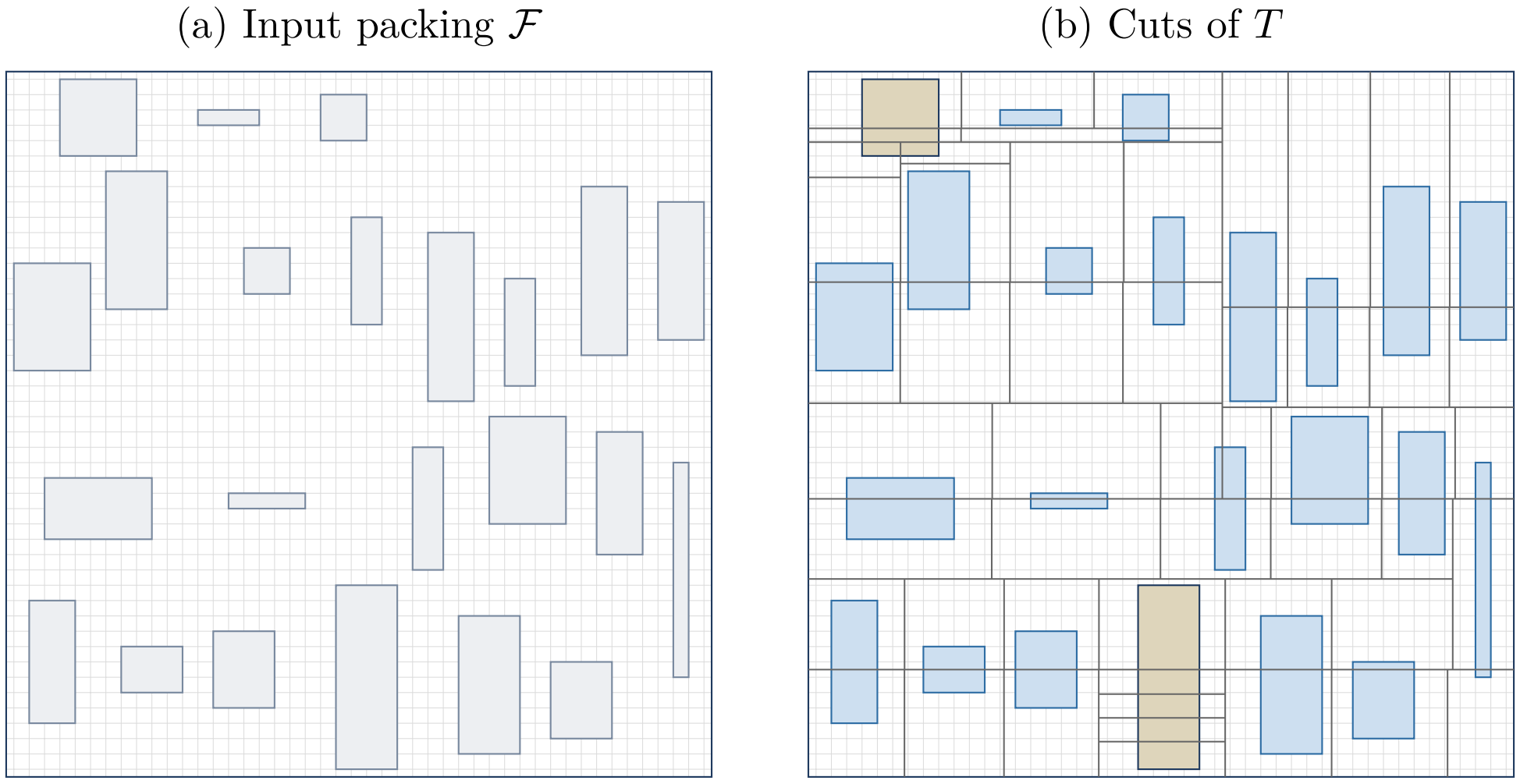
\begin{figure}[!htb]
\centering
\begin{fitfigure}
\begin{tikzpicture}[x=.13cm,y=.13cm,font=\small,
                    input rectangle/.style={draw=ink!60,fill=ink!8},
                    tree cut/.style={draw=black!60,line width=.38pt}]
  \node[above] at (23.5,47) {(a) Input packing $\F$};
  \drawinitgrid
  \drawinitFzero{input rectangle}
  \drawinitrow{input rectangle}{\initUncutRect}
  \drawinitrow{input rectangle}{\initFourFragments}
  \drawinitrow{input rectangle}{\initFiveFragments}
  \begin{scope}[xshift=6.8cm]
    \node[above] at (23.5,47) {(b) Cuts of $T$};
    \drawinitgrid
    \drawinitFzero{target}
    \drawinitrow{target}{\initUncutRect}
    \drawinitrow{draw=ink,fill=algtan}{\initFourFragments}
    \drawinitrow{draw=ink,fill=algtan}{\initFiveFragments}
    \drawinitcuts{tree cut}{\initOtherCuts}
    \drawinitcuts{tree cut}{\initSampledBars}
    \drawinitcuts{tree cut}{\initUnselectedBar}
  \end{scope}
\end{tikzpicture}
\end{fitfigure}
\caption{For these $23$ rectangles the gray cuts give each blue rectangle at most three leaf fragments. The two tan rectangles have four and five fragments.}\label{fig:init-packing}
\end{figure}

Select each distinct bar independently with probability $1/2$. Keep a rectangle if its bar is
selected and no other selected bar crosses its interior. At most one other bar crosses it, so
some outcome keeps a family $\F_1$ of size at least $|\F_0|/4\ge n/24-O(G)$. Call the bars of
these rectangles retained.

\begin{figure}[!htb]
\centering
\begin{fitfigure}
\begin{tikzpicture}[x=.14cm,y=.14cm,font=\small,
                    other rectangle/.style={draw=black!48,fill=black!7}]
  \drawinitgrid
  \drawinitFzero{target}
  \drawinitrow{other rectangle}{\initUncutRect}
  \drawinitrow{other rectangle}{\initFourFragments}
  \drawinitrow{other rectangle}{\initFiveFragments}
  \drawinitrow{draw=ink,fill=blueedge!45}{\initBridge}
  \drawinitcuts{slice}{\initSampledBars}
  \drawinitcuts{slice}{\initUnselectedBar}
  \node[anchor=west,text=cut,inner sep=2pt] at (46.5,7.4992) {$c_1$};
  \node[anchor=west,text=cut,inner sep=2pt] at (46.5,18.6356) {$c_2$};
  \node[anchor=east,text=ink,inner sep=2pt] (exampleR) at (39.5,13.7) {$R$};
  \draw[->,draw=ink] (exampleR.east) -- (44,13.7);
\end{tikzpicture}
\end{fitfigure}
\caption{Each red bar is the first cut of a blue rectangle. The bar of $R$ is $c_1$, but $c_2$ also crosses $R$, illustrating why we sample the bars.}\label{fig:init-bars}
\end{figure}
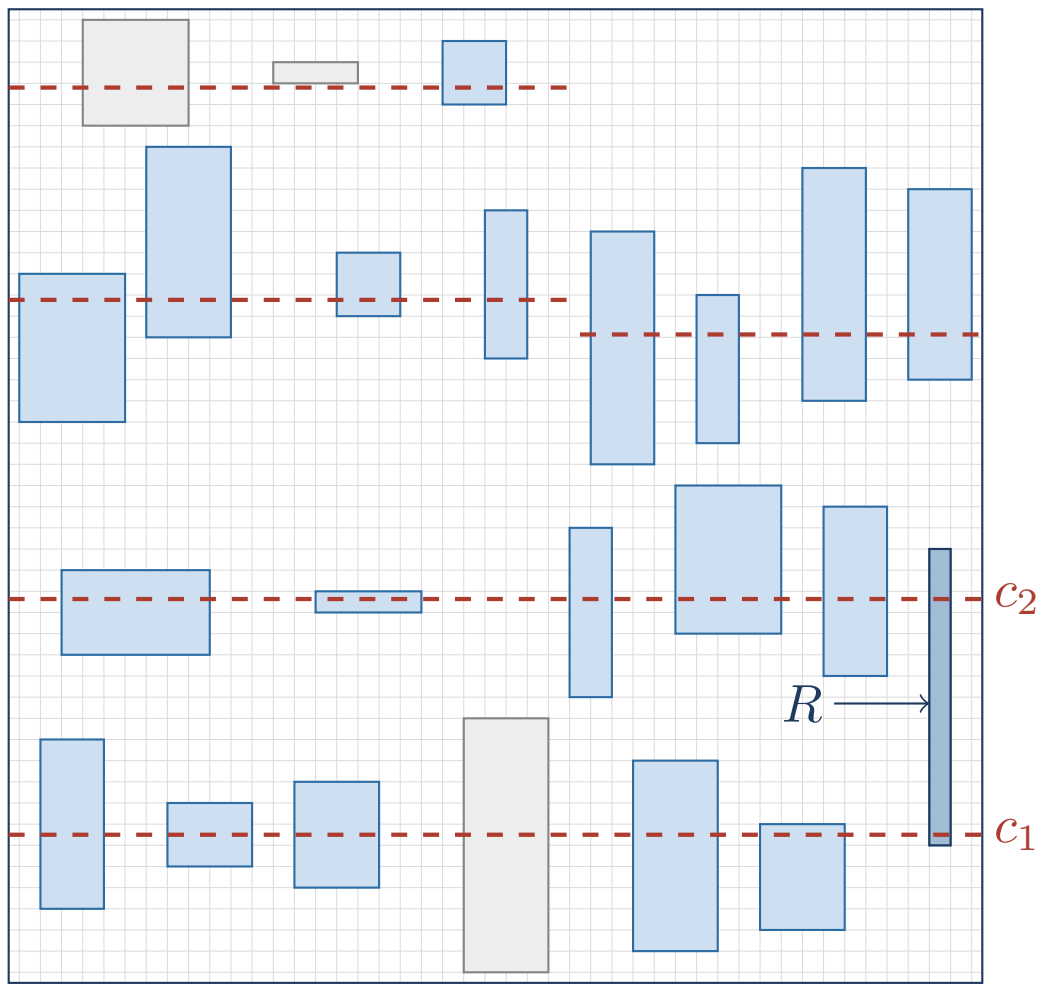

\step{Counting retained bars}
Choose one representative on each of the $s$ retained bars. If $s=0$, the empty system
suffices. Prune $T$ to the paths from the root to nodes cutting retained bars. Each leaf
contains its representative intact, since its bar was its first cut. Thus the pruned tree
separates the leaf representatives and has at most $G$ leaves, at most $G-1$ branching nodes,
and at most $2G-1$ maximal chains of one-child nodes.

Along such a chain each retained bar either lowers the top of the continuing cell (its child's
cell) or raises its bottom. Pair consecutive bars of the more frequent type, saving the first
representative of each pair (Figure~\ref{fig:init-chain}). For a top-lowering pair at heights
$y_1>y_2$, let $R$ be the saved rectangle and $Q$ the continuing cell after the second cut. If
$(x,y)$ were interior to both, then $(x,y_2)$ would be interior to $R$ and on the second bar,
since $y<y_2<y_1$ and $R$ crosses $y_1$. This contradicts retention. The bottom-raising case
follows by reflection. Cut between the interior-disjoint rectangles $R,Q$, leave $R$ intact,
and trim the other piece to $Q$ along its sides. All later saved representatives on this branch
lie in $Q$, since each is intact until its own bar. Using these replacements and the original
cuts elsewhere, including at branching nodes, separates all saved representatives in one tree.
A chain with $b$ retained bars saves at least $b/4-1$. Since only $O(G)$ bars are at leaves or
branching nodes, $s/4-O(G)\le G$, giving $s=O(G)$.

\begin{figure}[!htb]
\centering
\begin{minipage}{.94\linewidth}\centering
\begin{fitfigure}
\begin{tikzpicture}[x=.83cm,y=.60cm,font=\small,
  primary cut/.style={draw=cut,very thick},
  bottom bar/.style={draw=ink!65,thick,densely dashed},
  vertical cut/.style={draw=ink!70,thick,densely dotted},
  other rep/.style={draw=black!45,fill=black!9},
  trimming/.style={draw=ink!65,densely dashed},
  pair mark/.style={draw=ink!75,thin}]
\node at (3.1,7.03) {(a) Original cuts along the chain};
\draw[container] (0,0) rectangle (6.2,6.45);
\draw[other rep] (4.60,4.30) rectangle (5.10,4.80);
\draw[other rep] (4.94,2.40) rectangle (5.52,2.98);
\draw[other rep] (3.14,.60) rectangle (3.67,1.22);
\draw[other rep] (3.97,1.50) rectangle (4.68,2.07);
\draw[target] (.48,4.10) rectangle (1.68,6.17);
\draw[target] (2.88,3.02) rectangle (3.89,3.99);
\draw[primary cut] (0,5.65) -- (6.2,5.65)
  node[right] {$T_1$};
\draw[vertical cut] (2.25,5.65) -- (2.25,0);
\node[anchor=east] at (2.23,2.90) {$V$};
\draw[bottom bar] (2.25,.95) -- (6.2,.95)
  node[right] {$B_1$};
\draw[primary cut] (2.25,4.55) -- (6.2,4.55)
  node[right] {$T_2$};
\draw[primary cut] (2.25,3.50) -- (6.2,3.50)
  node[right] {$T_3$};
\draw[bottom bar] (2.25,1.80) -- (6.2,1.80)
  node[right] {$B_2$};
\draw[primary cut] (2.25,2.70) -- (6.2,2.70)
  node[right] {$T_4$};
\node at (1.08,5.08) {$R_1$};
\node[font=\footnotesize] at (3.385,3.23) {$R_3$};

\begin{scope}[shift={(7.7,0)}]
\node at (3.1,7.03) {(b) Cuts that save $R_1$ and $R_3$};
\fill[bluefill!30] (2.25,.95) rectangle (6.2,4.55);
\fill[bluefill!85] (2.25,1.80) rectangle (6.2,2.70);
\draw[container] (0,0) rectangle (6.2,6.45);
\draw[target] (.48,4.10) rectangle (1.68,6.17);
\draw[target] (2.88,3.02) rectangle (3.89,3.99);
\draw[primary cut] (2.25,0) -- (2.25,6.45);
\draw[trimming] (2.25,.95) -- (6.2,.95);
\draw[trimming] (2.25,4.55) -- (6.2,4.55);
\draw[primary cut] (2.25,2.70) -- (6.2,2.70);
\draw[trimming] (2.25,1.80) -- (6.2,1.80);
\node at (1.08,5.13) {$R_1$};
\node at (3.385,3.505) {$R_3$};
\node[anchor=east] at (5.83,3.65) {$Q_1$};
\node[anchor=east] at (5.83,2.25) {$Q_2$};
\end{scope}

\node[anchor=west] at (0,-.70) {Chain order};
\node[text=cut] (chainT1) at (3.10,-.70) {$T_1$};
\node (chainV) at (4.60,-.70) {$V$};
\node (chainB1) at (6.10,-.70) {$B_1$};
\node[text=cut] (chainT2) at (7.60,-.70) {$T_2$};
\node[text=cut] (chainT3) at (9.10,-.70) {$T_3$};
\node (chainB2) at (10.60,-.70) {$B_2$};
\node[text=cut] (chainT4) at (12.10,-.70) {$T_4$};
\draw[->,draw=ink!75] (chainT1) -- (chainV);
\draw[->,draw=ink!75] (chainV) -- (chainB1);
\draw[->,draw=ink!75] (chainB1) -- (chainT2);
\draw[->,draw=ink!75] (chainT2) -- (chainT3);
\draw[->,draw=ink!75] (chainT3) -- (chainB2);
\draw[->,draw=ink!75] (chainB2) -- (chainT4);
\draw[pair mark] (3.10,-1.04) -- (3.10,-1.29)
  -- (7.60,-1.29) -- (7.60,-1.04);
\draw[pair mark] (9.10,-1.04) -- (9.10,-1.29)
  -- (12.10,-1.29) -- (12.10,-1.04);
\node at (5.35,-1.66) {Pair $(T_1,T_2)$};
\node at (10.60,-1.66) {Pair $(T_3,T_4)$};
\end{tikzpicture}
\end{fitfigure}
\caption{Pair the top-lowering bars $(T_1,T_2)$ and $(T_3,T_4)$, skipping the bottom-raising bars and the vertical cut. In (b) a vertical cut separates $R_1$ from $Q_1$, then a horizontal cut separates $R_3$ from $Q_2$. Dashed cuts trim to the continuing cells.}\label{fig:init-chain}
\end{minipage}
\end{figure}
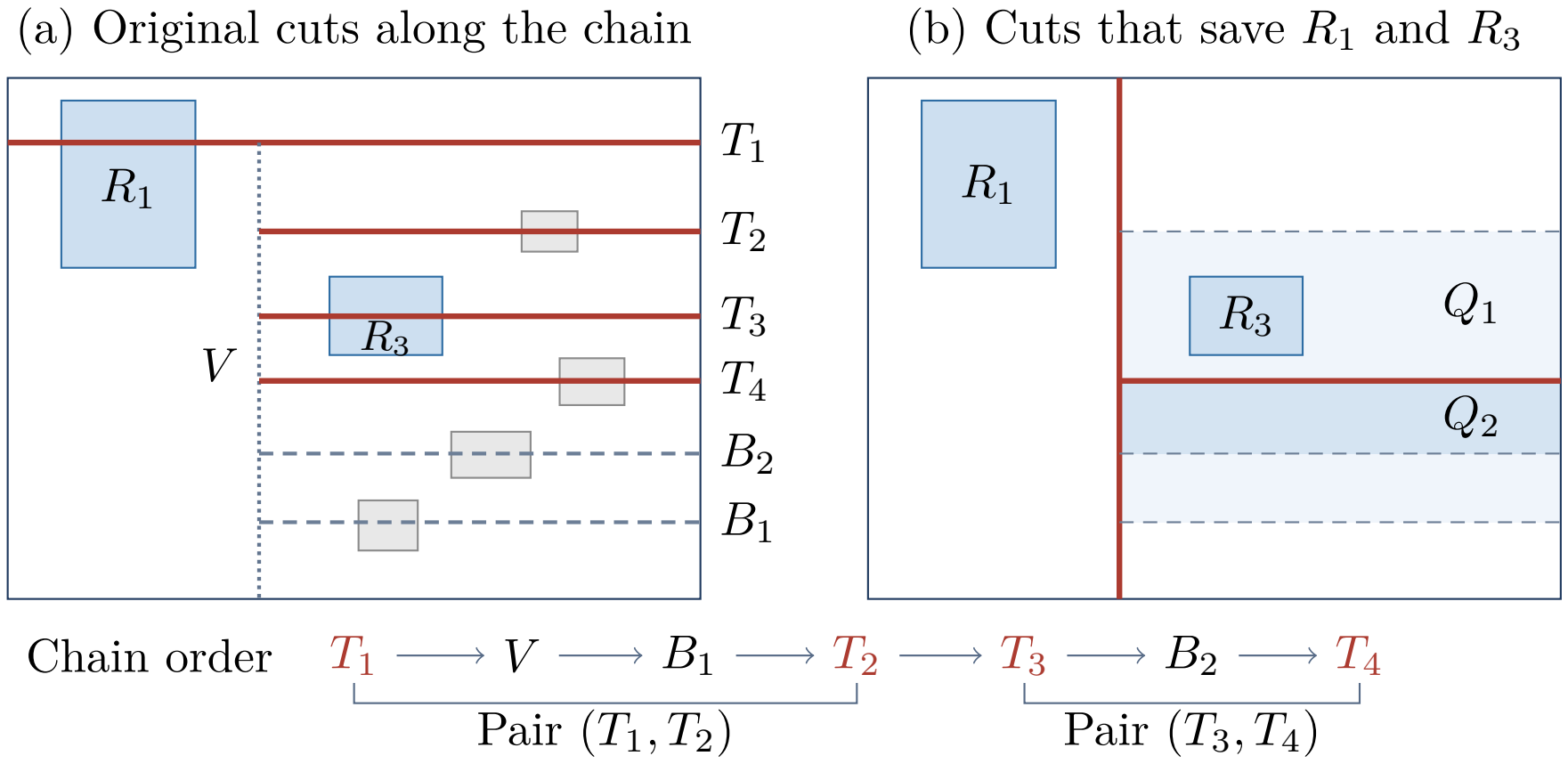

\step{Disjoint boxes}
Extend vertical walls up and down from each interior retained-bar endpoint to the next bar or
sheet boundary. Several endpoints may lie on the same vertical cut, so merge coincident walls.
Every $R\in\F_1$ lies strictly inside its bar's horizontal span by perturbation and meets no
other retained bar. A wall entering $R$ starts outside it. On that vertical line $R$ spans its
own bar, so the wall ends there. A row has disjoint open $x$-projections, so each wall costs at
most one rectangle. Discard these $O(s)$ rectangles.

Wall endpoints subdivide the bars into $O(s)$ segments. Over each open segment the nearest bar
or sheet edge above and below is fixed, since a change creates a wall. Independently mark each
retained bar with probability $1/2$. For each segment on a marked bar whose two neighbors are
unmarked or sheet edges, form the room of its width extending to those neighbors
(Figure~\ref{fig:init-rooms}). Rooms on the same bar have disjoint open spans. Overlapping
rooms on distinct bars would make two marked bars consecutive, contrary to the marking rule. A
surviving rectangle fits in one segment's width, since it crosses no wall, and between its
neighbors, since it crosses neither neighboring bar. Its room is formed with probability at
least $1/8$. Some choice therefore keeps at least $(|\F_1|-O(s))/8$ targets. Discard rooms with
fewer than $K$ targets at a cost of $O(Ks)$. The bounding rectangles of the remaining rows lie
inside their respective rooms, giving disjoint boxes of load at least $K$ and total load at
least $n/192-O(KG)$.

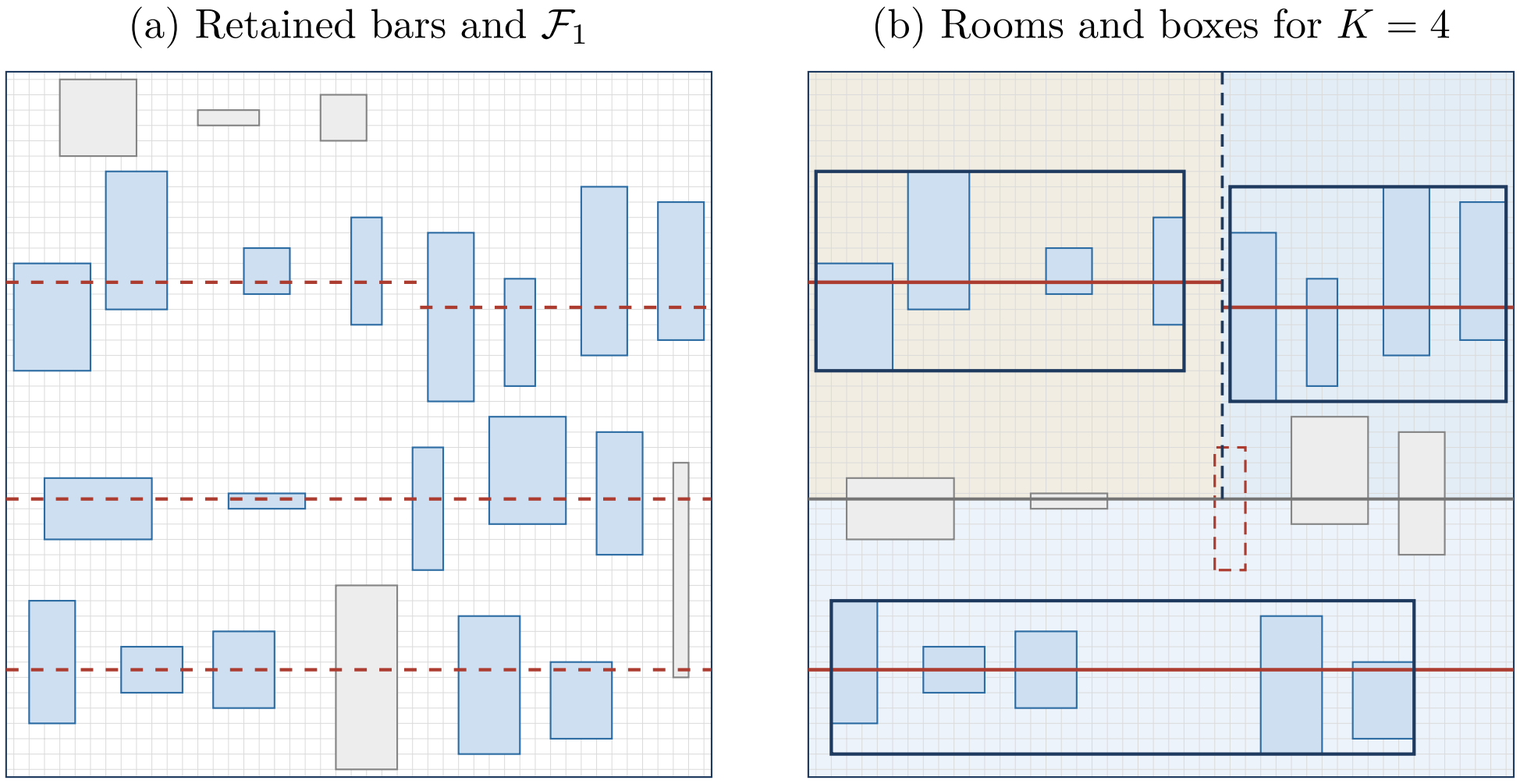
\begin{figure}[!htb]
\centering
\begin{fitfigure}
\begin{tikzpicture}[x=.13cm,y=.13cm,font=\small,
                    discarded/.style={draw=black!48,fill=black!7}]
  \node[above] at (23.5,47) {(a) Retained bars and $\F_1$};
  \drawinitgrid
  \drawinitrow{discarded}{\initUncutRect}
  \drawinitrow{discarded}{\initFourFragments}
  \drawinitrow{discarded}{\initFiveFragments}
  \drawinitrow{discarded}{\initTopBarRect}
  \drawinitrow{discarded}{\initBridge}
  \drawinitrow{target}{\initA}
  \drawinitrow{target}{\initB}
  \drawinitrow{target}{\initBWall}
  \drawinitrow{target}{\initC}
  \drawinitrow{target}{\initD}
  \drawinitcuts{slice}{\initSampledBars}
  \begin{scope}[xshift=6.8cm]
    \node[above] at (23.5,47) {(b) Rooms and boxes for $K=4$};
    \fill[bluefill!36] (.5,.5) rectangle (46.5,18.6356);
    \fill[algtan!42] (.5,18.6356) rectangle (27.4925,46.5);
    \fill[bluefill!57] (27.4925,18.6356) rectangle (46.5,46.5);
    \drawinitgrid
    \drawinitrow{target}{\initA}
    \drawinitrow{discarded}{\initB}
    \drawinitrow{target}{\initC}
    \drawinitrow{target}{\initD}
    \drawinitrow{draw=cut,densely dashed,line width=.6pt}{\initBWall}
    \drawinitcuts{black!54,line width=.75pt}{\initUnmarkedBar}
    \drawinitcuts{draw=cut,line width=.85pt}{\initMarkedBars}
    \draw[ink,densely dashed,line width=.7pt] (27.4925,18.6356) -- (27.4925,46.5);
    \draw[container,thick] (2,2) rectangle (40,12);
    \draw[container,thick] (1,27) rectangle (25,40);
    \draw[container,thick] (28,25) rectangle (46,39);
  \end{scope}
\end{tikzpicture}
\end{fitfigure}
\caption{In (a) two selected bars cross the tall gray rectangle. In (b) a wall removes the dashed rectangle. The marked bars are red, the rooms shaded, and the new boxes outlined in bold.}\label{fig:init-rooms}
\end{figure}

\end{proof}

\subsection{Local separation of targets}
The targets in each box form a row, meaning that their open
$x$-projections are pairwise disjoint. Once the box is isolated,
vertical cuts separate its targets. We want a tiling in which each cell meets few boxes and
admits its own cutting tree for almost all of its targets.

We use the cutting method of de Berg and Schwarzkopf~\cite[Sections~2.1--2.2]{ds}
on the top edges of the boxes in the following form.
\begin{lemma}[Shallow rectangular tiling]\label{l:tiling}
For every packing of $p\ge1$ rectangles in a sheet and every integer
$1\le D\le p$, there is a tiling of the sheet by $O(p/D)$ rectangular
cells. The interior of each cell meets the interiors of $O(D)$ input
rectangles. Each horizontal cell side lies on the top edge of an
input rectangle or on the sheet boundary.
\end{lemma}
\begin{proof}
We rank the side coordinates on each axis as in the preliminaries
and work in the ranked sheet $[0,2p+1]^2$. Let $\mathcal S$ be the
$p$ top edges of the ranked rectangles. These segments lie at
distinct $y$-coordinates and have distinct endpoint $x$-coordinates.

For any subset $A\subseteq\mathcal S$, we sweep a vertical line
across the sheet. At each position away from segment endpoints, we
consider the intervals between consecutive segments of $A$ met by
the line, including the bottom and top of the sheet as boundaries.
Each interval traces a rectangular cell for as long as its two
boundaries remain consecutive. The closures of these cells tile the
sheet. We begin with one interval at the left side of the sheet.
At a left endpoint one interval splits into two, and at a right
endpoint two intervals merge into one. Thus there are at most
$1+3|A|$ cells, and their horizontal sides lie on segments of $A$
or on the sheet boundary.

Let $s_Q$ be the number of segments of $\mathcal S$ that meet the
interior of a cell $Q$ in this tiling. We refine $Q$ into
$O((1+s_Q/D)^2)$ smaller cells. We clip the $s_Q$ segments to $Q$
and use vertical dividers to form $O(1+s_Q/D)$ strips, with at most
$D$ endpoints in the interior of each strip. We obtain these strips
by ordering the endpoints strictly inside $Q$ by $x$-coordinate
and placing dividers between consecutive groups of $D$ endpoints.
In a strip, we order the segments that span its full width by
height and use every $D$th segment as a horizontal divider. There
are $O(1+s_Q/D)$ cells per strip. Each cell interior meets fewer
than $D$ spanning segments. Any other segment meeting that
interior has an endpoint strictly inside the strip, so there are
at most $D$ such segments. Each horizontal side of a refined cell
is inherited from $Q$ or lies on a spanning segment.

To choose $A$, consider any cell $Q$ that can occur in the sweep.
Each horizontal side away from the sheet boundary is supported
by a segment, and each vertical side away from the sheet boundary
is set by a segment endpoint. Let $d_Q\le4$ count the distinct
segments so determined. The cell occurs exactly when $A$ contains
these $d_Q$ segments and none of the $s_Q$ segments meeting its
interior. Indeed, the two horizontal boundaries are then consecutive
between the vertical sides of $Q$.
At each vertical side away from the sheet boundary, the defining
endpoint either begins or ends a horizontal boundary of $Q$ or
belongs to a segment between those boundaries just outside $Q$.
In either case the interval cannot continue past that side.

Refining a cell can cost quadratically in $s_Q/D$. We compare two
sampling rates to show that cells with large $s_Q$ occur exponentially
less often at the higher rate, enough to pay for their refinement.
Let $P_u(Q)$ be the probability that $Q$ occurs when we select each
input segment independently with probability $u$. The preceding
characterization gives $P_u(Q)=u^{d_Q}(1-u)^{s_Q}$. With
$q=1/(2D)$, we have
\[
 \frac{P_q(Q)}{P_{q/2}(Q)}
 =2^{d_Q}\left(\frac{1-q}{1-q/2}\right)^{s_Q}
 \le 16e^{-qs_Q/2}.
\]
Since $qs_Q/2=s_Q/(4D)$ and $(1+t)^2e^{-t/4}$ is bounded for $t\ge0$, the expected number
of cells after refinement is
\[
 O\!\left(\sum_Q P_q(Q)(1+s_Q/D)^2\right)
 =O\!\left(\sum_Q P_{q/2}(Q)\right)
 =O(p/D).
\]
The sums range over all possible cells from the sweep. The last
bound follows from $1+3|A|$, the expected sample size $pq/2$ at
probability $q/2$, and $D\le p$. We fix a sample attaining this
bound. Its refined cells each meet $O(D)$ top edges in their
interiors and have horizontal sides on top edges or the sheet
boundary.

Suppose the interior of a ranked rectangle meets the interior of a
cell. If the rectangle's top edge is below the cell's top side,
the top edge meets the cell interior. If the rectangle extends
above the cell's top side, its interior meets that side and thus
either extends outside the sheet or overlaps the rectangle
supporting the side. Both are impossible. At most one rectangle
has its top edge at the height of the cell's top side, since top
edges have distinct $y$-coordinates. Hence each cell interior
meets $O(D)$ rectangle interiors.

To return to the given sheet, we map the ranks on each axis to
their original coordinates and map the two extreme coordinates of
the ranked sheet to the corresponding sides of the given sheet.
Linear interpolation defines a continuous nondecreasing map on
each axis. The product map sends each ranked rectangle to its
original rectangle and each cell to a possibly degenerate rectangle.
Disjointness of open projections persists under the maps, so the
positive-area cell images have disjoint interiors and no cell
acquires an additional positive-area intersection with an input
rectangle. The positive-area images cover the sheet because their
union is closed and the remaining images have zero area. The
horizontal sides of the cell images lie on the image top edges or
the sheet boundary. This gives the claimed tiling.
\end{proof}

\begin{lemma}[Separation of rows in disjoint rectangles]\label{l:sweep}
Suppose a sheet contains $s\ge1$ rectangular containers with pairwise
disjoint interiors, each holding a row of targets. Guillotine cuts
separate all but $O(s\log s)$ targets.
\end{lemma}
\step{Proof idea}
Bisect the ordered $x$-coordinates of the container sides recursively.
Before each vertical cut, isolate any container fragment spanning the
current piece from left to right with cuts along its horizontal sides,
then separate the targets of that fragment by vertical cuts. Each remaining fragment has an
original vertical side strictly inside its strip. Thus a container can
lose a target in at most two strips per depth, one for each side, and a
vertical cut crosses at most one member of its row. There are $O(\log s)$
depths.

\begin{proof}
Build a binary subdivision of the sheet's $x$-interval. For each
interval $J$, split at the median of the distinct $x$-coordinates of
vertical container sides strictly inside $J$. Stop if there is no such
coordinate. There are at most $2s$ coordinates initially, and each
child has at most half as many strictly inside it as its parent. The
depth is $O(\log s)$.

In each current piece with $x$-interval $J$, first isolate every
positive-area container fragment that spans the width of the piece.
Cut along its horizontal sides whenever they lie strictly inside the
piece. These cuts miss the interiors of all other fragments because
any fragment straddling such a side would overlap the spanning
fragment in positive area. Separate the surviving targets of the isolated
fragment by vertical cuts between their open $x$-projections. In every
remaining piece with targets, cut vertically at the median chosen for
$J$ and discard targets crossed by the cut. When $J$ has no median,
every positive-area fragment spans the width and has already been
processed.

Consider a container fragment at the time of a median cut. It does not
span $J$, so at least one original vertical side of its container lies
strictly inside $J$. At each depth the intervals have disjoint
interiors. A given container can therefore be affected by median cuts
in at most two intervals at this depth. In any one interval it occurs
in at most one piece still awaiting the cut, since the horizontal
cuts that isolate spanning fragments never divide another fragment.
Each occurrence costs at most one target because the container's
targets form a row. Summing $O(s)$ losses per depth proves the claim.
\end{proof}

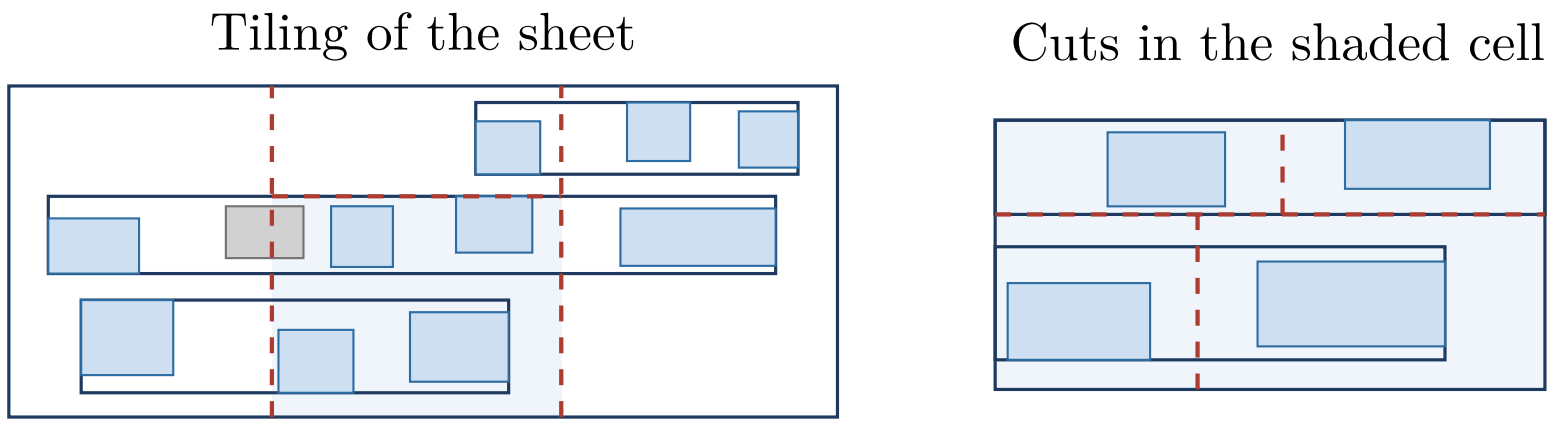
\begin{figure}[htb]
\centering
\begin{fitfigure}
\begin{tikzpicture}[x=.87cm,y=.73cm,font=\small,
  box edge/.style={draw=ink,line width=.6pt},
  lost/.style={draw=black!55,fill=black!18}]
\begin{scope}
  \node[above] at (3.15,3.05) {Tiling of the sheet};
  \fill[bluefill!30] (2,0) rectangle (4.2,2);
  \draw[box edge] (0,0) rectangle (6.3,3);
  \draw[box edge] (.3,1.3) rectangle (5.83,2);
  \draw[box edge] (.55,.22) rectangle (3.8,1.06);
  \draw[box edge] (3.55,2.2) rectangle (6,2.85);
  \foreach \xl/\yl/\xr/\yr in {.3/1.3/.99/1.8,2.45/1.36/2.92/1.91,3.4/1.49/3.98/2,4.65/1.37/5.83/1.89,.55/.38/1.25/1.06,2.05/.22/2.62/.79,3.05/.32/3.8/.95,3.55/2.2/4.04/2.68,4.7/2.32/5.18/2.85,5.55/2.26/6/2.77}
    \draw[target] (\xl,\yl) rectangle (\xr,\yr);
  \draw[lost] (1.65,1.44) rectangle (2.24,1.91);
  \draw[slice] (2,0)--(2,3) (4.2,0)--(4.2,3) (2,2)--(4.2,2);
\end{scope}
\begin{scope}[xshift=6.35cm]
  \node[above] at (2.35,3.05) {Cuts in the shaded cell};
  \begin{scope}[shift={(.2,.25)},xscale=1.9,yscale=1.22]
    \fill[bluefill!30] (0,0) rectangle (2.2,2);
    \draw[box edge] (0,0) rectangle (2.2,2);
    \draw[box edge] (0,1.3) rectangle (2.2,2);
    \draw[box edge] (0,.22) rectangle (1.8,1.06);
    \foreach \xl/\yl/\xr/\yr in {.45/1.36/.92/1.91,1.4/1.49/1.98/2,.05/.22/.62/.79,1.05/.32/1.8/.95}
       \draw[target] (\xl,\yl) rectangle (\xr,\yr);
    \draw[slice] (0,1.3)--(2.2,1.3) (1.15,1.3)--(1.15,2) (.81,0)--(.81,1.3);
  \end{scope}
\end{scope}
\end{tikzpicture}
\end{fitfigure}
\caption{The left vertical divider crosses the gray target. Within the shaded
cell, a horizontal cut isolates the upper row, and vertical cuts separate
the surviving targets.}\label{fig:local-rows}
\end{figure}

\begin{lemma}[Local separation of a box system]\label{l:shallow}
For any system of $p\ge1$ boxes and any integer $1\le D\le p$, there
is a tiling of the sheet by $O(p/D)$ rectangular cells, each meeting
$O(D)$ boxes in positive area. We can discard $O(p\log D)$ targets so
that each remaining target lies wholly in one cell and the remaining
targets in each cell are separable within that cell.
\end{lemma}
\step{Proof idea}
Use Lemma~\ref{l:tiling} on the boxes. The horizontal cell sides miss
all target interiors, and each vertical side cuts at most one target
from each row it meets. There are only $O(p)$ box--cell incidences, so
$O(p)$ boundary losses suffice. Within each cell the clipped boxes still
hold rows. Applying Lemma~\ref{l:sweep} there costs $O(\log D)$ per
box--cell incidence. See Figure~\ref{fig:local-rows}.

\begin{proof}
Apply Lemma~\ref{l:tiling} to the $p$ bounding rectangles. For each cell
$Q$, let $s_Q$ count the boxes whose intersections with $Q$ have
positive area. The tiling has $O(p/D)$ cells and
$s_Q=O(D)$ for every cell, so $\sum_Q s_Q=O(p)$.

Every horizontal side of a cell lies on the sheet boundary or on the
top edge of a box. It misses the interiors of all targets because the
boxes have disjoint interiors and each target lies in its own box.
Each vertical side of $Q$ crosses at most one target of each box
meeting $Q$ in positive area, since the targets of that box have disjoint
open $x$-projections. Discard targets whose interiors meet cell
boundaries. Each such target crosses the relative interior of some
vertical cell side, and the two vertical sides per cell give a total
loss of at most $2\sum_Q s_Q=O(p)$. Every remaining target is wholly
contained in one cell.

In each cell $Q$ with $s_Q>0$, clip those $s_Q$ boxes to $Q$. The
positive-area fragments have disjoint interiors, and the surviving
targets in each still form a row. Lemma~\ref{l:sweep} separates all
but $O(s_Q\log s_Q)$ targets in this cell (empty rows may be omitted).
Since $s_Q=O(D)$ and $\sum_Q s_Q=O(p)$, this costs $O(p\log D)$ in
total, including the boundary losses.
\end{proof}

\subsection{One grouping round}
A grouping round pools targets from several old boxes to form new rows.
The parameter $M$ prescribes the minimum load of each new box, and
$D$ controls how many old boxes can contribute targets in one cell.
\begin{lemma}[Grouping]\label{l:round}
Let a box system have $m$ targets in $p$ boxes, and suppose every
separable subfamily of its targets has size at most $G$. For any
integers $D,M\ge1$, some subfamily of $m'$ targets forms an $M$-system,
where
\[
 m-m'=O\!\left(G+p\log D+\frac{mD}{M}+\frac{Mp}{D}\right).
\]
\end{lemma}
\step{Proof idea}
For $p\ge D$, first separate targets locally by Lemma~\ref{l:shallow}.
In each cell, sort one interior point per surviving target from left to
right. Vertical dividers group these points into \emph{full} tiles of $2M$ points,
with at most one smaller tile per cell. The tiles form a tiling of the sheet. The $O(m/M)$ dividers cut
$O(D)$ targets each. By Theorem~\ref{f:bsp}, there is one cutting tree
whose leaves refine all the tiles. Targets that remain whole in a leaf
can be separated there by the local tree, so at most $G$ targets
survive this common tree intact.

\begin{figure}[htb]
\centering
\begin{fitfigure}
\begin{tikzpicture}[x=.8cm,y=.6cm,font=\small]
\newcommand{\rowtargets}{%
 \foreach \x/\y/\w/\h in {.28/.53/.69/1.0,1.35/.88/.74/1.02,2.75/.63/.65/.77,4.05/.69/.95/.77}
   \draw[target] (\x,\y) rectangle ++(\w,\h);}
\draw[container] (0,0) rectangle (5.4,2.35);
\rowtargets
\draw[draw=ink,fill=ink!10] (2.3,1.65) rectangle (3.45,2.12);
\draw[draw=ink,fill=ink!10] (1.25,.15) rectangle (2.45,.48);
\draw[slice] (0,1.15)--(5.4,1.15);
\node at (6,1.16) {$\longrightarrow$};
\begin{scope}[shift={(6.6,0)}]
  \draw[container] (.28,.53) rectangle (5.0,1.90);
  \rowtargets
\end{scope}
\end{tikzpicture}
\end{fitfigure}
\caption{A single horizontal split of a full tile with $2M=6$ targets
crosses four rectangles. Their bounding rectangle gives the new box.
The two gray targets survive the split intact.}\label{fig:row}
\end{figure}
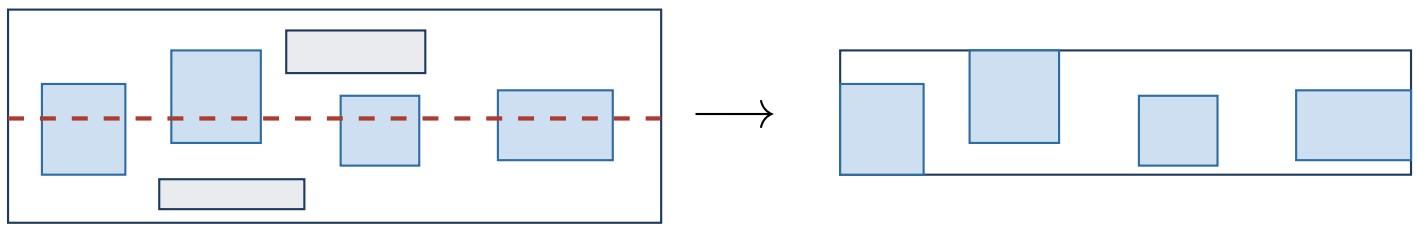

In a full tile split just once horizontally, the targets crossed by
the cut form a new row because they have disjoint open $x$-projections
(Figure~\ref{fig:row}). We keep the row if it has at least $M$ targets.
A single vertical cut crosses only $O(D)$ targets. For $t$ tiles, the common tree has
at most $2t-1$ leaves, so the number of full
tiles split more than once is at most the number of untouched full
tiles (those forming a single leaf) plus the number of smaller tiles. The targets of untouched tiles  already
count toward $G$ or the divider losses, and the smaller tiles cost
$O(Mp/D)$. For $p<D$, Lemma~\ref{l:sweep} bounds $m$ by
$G+O(p\log D)$.

\begin{proof}
The empty case is immediate. If $1\le p<D$, Lemma~\ref{l:sweep} on
the whole sheet separates all but $O(p\log p)$ targets. Hence
$m\le G+O(p\log D)$ and the empty $M$-system suffices.
Suppose $p\ge D$. Lemma~\ref{l:shallow} gives $O(p/D)$ cells, each
meeting $O(D)$ boxes. It discards $O(p\log D)$ targets and supplies
a cutting tree separating the remaining targets in each cell.

\step{Tiles with equal numbers of assigned targets}
Choose one interior point of each surviving target so that all chosen
$x$-coordinates are distinct. Within each cell, order its points from
left to right. Place vertical dividers in the gaps between consecutive
groups of $2M$ points, including a divider before a shorter final group
when such a group exists. Call a tile with $2M$ points \emph{full}.
There is at most one residual tile per cell, counting an empty cell
as a residual tile. Let $f\le m/(2M)$ be the number of full tiles and
$b=O(p/D)$ the number of residual tiles.

For a full tile $Q$, let $W_Q$ consist of the targets whose chosen
points lie in $Q$ and that lie wholly in $Q$, and put
$e_Q=2M-|W_Q|$. Each of the $e_Q$ missing targets crosses a vertical
divider of its cell, since it was wholly in the cell before the tiles
were formed. On either vertical side of $Q$ at most one target per
old box can be crossed, and the cell meets $O(D)$ boxes. Thus
$e_Q=O(D)$ and $\sum_{Q\text{ full}}e_Q=O(Df)=O(mD/M)$. In particular,
a vertical cut through any one tile crosses at most $O(D)$ targets.

\step{A common cutting tree}
Apply the tiling bound of Theorem~\ref{f:bsp} to all $f+b$ tiles. The
resulting tree has at most $2(f+b)-1$ leaves, each contained in one
tile. Count one split whenever a cut divides a positive-area fragment
of a tile into two. Initially each tile has one fragment, and at the
end the fragments are precisely the leaves. There are therefore at most
$f+b-1$ splits. If $u$ full tiles are untouched and $v$ full tiles
are split at least twice, the full tiles alone account for at least
$f-u+v$ splits. Consequently $v\le u+b$.

For a full tile $Q$, let $g_Q$ count the targets of $W_Q$ that lie
wholly in a leaf of the common tree. Every such leaf $A$ is contained
in $Q$ and in its original cell. The cell's local cutting tree
separates all these targets. Restrict that tree to $A$ and append it
there. Doing this independently in all such leaves separates all
targets counted by all $g_Q$ in one tree, so $\sum_Q g_Q\le G$.

\step{New rows and losses}
Discard an untouched full tile. Its loss is $2M=e_Q+g_Q$. Also discard
a full tile split just once vertically. It loses
$2M\le e_Q+g_Q+O(D)$ because its only split crosses at most $O(D)$
members of $W_Q$.

For a full tile $Q$ split just once horizontally, the targets of $W_Q$
crossed by that split form a row because they all meet the cut line in their
interiors and have pairwise disjoint interiors. The other targets of
$W_Q$ are wholly in one of the two resulting leaves. The row thus has
size $2M-e_Q-g_Q$. Keep its bounding rectangle as a new box if the row
has at least $M$ members. This loses $e_Q+g_Q$ targets. Otherwise
$e_Q+g_Q>M$, so discarding the tile loses $2M<2(e_Q+g_Q)$.
The new boxes lie in different tiles and have disjoint interiors.

Finally discard every residual tile and every full tile split at
least twice. Their loss is at most $2M(v+b)\le 2Mu+4Mb$.
The quantity $2Mu$ is exactly $\sum_{Q\text{ untouched}}(e_Q+g_Q)$,
so charging this loss to untouched tiles at most doubles their
contribution. Including the initial local separation, the total loss is
\[
 O\!\left(p\log D+\sum_Q g_Q+\sum_Q e_Q+Df+Mb\right)
  =O\!\left(p\log D+G+\frac{mD}{M}+\frac{Mp}{D}\right).
\]
Every retained box has at least $M$ targets, as required.
\end{proof}

\subsection{Stopping the rounds}
The main goal in this subsection is to show that $O(\log^* n)$
grouping rounds suffice to establish the lower bound. We bound
the number of targets left at termination by dividing the sheet
into vertical strips and relating the retained targets to a
separable subfamily.

\begin{lemma}[Separation in vertical strips]\label{l:final}
Consider a nonempty $k$-system with $p$ boxes and $m$ targets.
Let $d$ be the maximum number of box interiors met by a
vertical line. Then
\[
 dk\le G,\qquad m\le G+O(p\log d).
\]
\end{lemma}
\begin{proof}
The $d$ boxes met by a vertical line attaining this maximum have
disjoint open $y$-projections. We cut horizontally between them,
then separate each row vertically. This separates at least $dk$
targets.

For the second bound, we sort the $2p$ distinct $x$-coordinates of
vertical box sides. We place full-height vertical dividers between
consecutive groups of $d$ coordinates. Each divider cuts at most
$d$ targets by the row property. A resulting strip meets at most
$d$ boxes crossing its left boundary and at most $d$ others
starting inside it. There are $O(p/d)$ strips since $d\le p$.
We apply Lemma~\ref{l:sweep} in each strip to the box fragments
and the targets contained wholly in the strip. Each application
discards $O(d\log d)$ targets because the strip meets $O(d)$ boxes.
The dividers and the local cutting trees separate all but
$O(p\log d)$ targets, so $m\le G+O(p\log d)$.
\end{proof}

\begin{theorem}[Universal lower bound]\label{th:lower}
Every packing $\F$ of $n\ge2$ rectangles satisfies $g(\F)=\Omega(n/\log^* n)$.
\end{theorem}
\begin{proof}
We use Lemma~\ref{l:init} with a sufficiently large absolute integer
$K$. At stage $i$ we have a $k_i$-system with $m_i$ targets and
$p_i$ boxes. Initially $k_0=K$ and $m_0\ge\alpha n-O(KG)$. We set
\[
 D_i=\lceil e^{\sqrt{k_i}}\rceil,\qquad
 M_i=\lceil\sqrt{k_i}\rceil D_i.
\]
We stop at the first stage $T$ with an empty system or $M_T>G$.
In the latter case another round could only produce the empty system,
since a box of load $M_T>G$ would contain more than $G$ separable targets.
Otherwise Lemma~\ref{l:round} gives a $k_{i+1}$-system with
$k_{i+1}=M_i$. Each box has at least $k_i$ targets, so
$p_i\le m_i/k_i$. The terms $p_i\log D_i$, $m_iD_i/M_i$, and
$M_ip_i/D_i$ are each $O(m_i/\sqrt{k_i})$. Hence
\[
 k_{i+1}\ge e^{\sqrt{k_i}},\qquad
 m_i-m_{i+1}=O(G+n/\sqrt{k_i}).
\]
For large enough $K$, the minimum loads $k_i$ at least quadruple in each round.
Hence $\sum_{i=0}^T k_i^{-1/2}\le2/\sqrt K$. Also
$k_{i+2}\ge\exp(\exp(\sqrt{k_i}/2))\ge e^{k_i}$. Thus two rounds
increase $\log^* k_i$ by at least one. A nonempty system has
$k_i\le n$. Thus $T=O(\log^* n)$, including a possible last
round that produces an empty system.

If the terminal system is empty, $m_T=0$. Otherwise
Lemma~\ref{l:final} gives $d\le G/k_T<M_T/k_T$ for its maximum
number $d$ of box interiors met by a vertical line. Since
$\log(M_T/k_T)=O(\sqrt{k_T})$ and $p_T\le n/k_T$, we have
$m_T\le G+O(n/\sqrt{k_T})$. Summing with the round losses gives
\[
 \alpha n-O(KG)\ \le\ m_0
 =m_T+\sum_{i<T}(m_i-m_{i+1})
 \ \le\ O(G\log^* n)+O(n/\sqrt K).
\]
The implicit constants are independent of $K$. We fix $K$ large
enough that the last term is at most $\alpha n/2$. As
$\log^*n\ge1$, rearrangement proves the theorem.
\end{proof}

\section{Upper bound}\label{sec:upper}

For each $n\ge2$, we construct a packing of $n$ rectangles in which every
separable subfamily has size $O(n/\log^* n)$. Each construction step places
tall rectangles among copies of a smaller packing. Separating some
of the tall rectangles forces cuts through the copies and therefore
reduces the number retained there. This increases the ratio of
packing size to maximum separable-subfamily size by a constant per step,
while the packing size grows at most exponentially per step.

\subsection{Intervals accounting for losses inside a copy}
We fix a nonempty packing $\F$ of size $n$ and let $G=g(\F)$. The first
ingredient assigns $G$ disjoint intervals to a copy of $\F$. Whenever a
separable selection avoids a vertical line through one of these intervals,
we can charge a loss of one to that interval. The following lemma makes
the losses additive.

\begin{lemma}[Intervals for a packing]\label{l:interval}
For every nonempty packing $\F$, there are $G=g(\F)$ pairwise disjoint closed intervals $J_1,\ldots,J_G$ of positive length on the $x$-axis with the following property. If a separable subfamily avoids vertical lines through the interiors of $q$ distinct intervals, it has size at most $G-q$. A line is avoided if it meets no interior of a selected rectangle.
\end{lemma}
\step{Proof idea}
Sweep the right boundary of a vertical strip from left to right. Whenever
the optimum among rectangles seen in full increases by $d$, put $d$
disjoint intervals in the gap just before that side coordinate. The
optimum inside a strip bounded by side coordinates is at most the
increase of the prefix optimum between its two sides, since a vertical
cut joins its selection to an optimal selection on the left. This
increase counts the intervals inside the strip. Tightening an arbitrary
strip to the extreme sides of its contained rectangles gives the same bound. The $q$ avoided lines split the selection
into strips. The $q$ intervals they cross lie wholly in none of the strips,
leaving at most $G-q$ intervals to count.

\begin{proof}
Let $e_1<\cdots<e_v$ be the distinct $x$-coordinates of vertical sides.
Write $a_j$ for the largest size of a separable selection of rectangles
whose right side is at or before $e_j$. Then $a_1=0$, $a_v=G$, and the
sequence is nondecreasing. In each gap $(e_{j-1},e_j)$ put
$a_j-a_{j-1}$ pairwise disjoint closed intervals of positive length.
This gives exactly $G$ intervals.

For a closed strip with horizontal range $I$, let $\F[I]$ consist of the
rectangles whose $x$-projections lie in $I$. If $I=[e_i,e_j]$, combine an
optimal selection from the prefix ending at $e_i$ with one from $\F[I]$.
A vertical cut at $e_i$ separates these selections, and their cutting
trees can be restricted to the two pieces. Their union is a separable
selection in the prefix ending at $e_j$. Consequently
$g(\F[I])\le a_j-a_i$, exactly the number of designated intervals in
$[e_i,e_j]$. For any other strip containing rectangles, tighten it to the
leftmost and rightmost sides of its contained rectangles. The optimum is
unchanged, and every interval in the tightened strip also lies in the
original strip. The bound by the number of whole designated intervals
therefore applies to all strips, including unbounded ones. For an empty
strip the claim is immediate.

Choose one avoided line in the interior of each of the $q$ distinct
intervals. Each selected rectangle lies wholly in one of the resulting
strips, and the selection in each strip is separable by restriction.
The $q$ intervals crossed by the lines lie wholly in no strip. Every
other interval lies wholly in at most one strip because it has positive
length. Summing the strip bounds gives at most $G-q$ selected rectangles.
\end{proof}

A \emph{copy} is an image under strictly increasing piecewise-linear
changes of the two coordinates. Such a map and its inverse preserve
rectangles and cutting trees. In a box we may thus prescribe any $G$
pairwise disjoint closed intervals of positive length strictly inside its
horizontal range, in left-to-right order. Map the original interval
endpoints to the prescribed endpoints, fit the two extreme rectangle sides
into the spaces at the ends, and interpolate linearly. Independently scale
the vertical coordinates to fit the box.

\subsection{The construction and its separating cuts}
We use the prescribed intervals to place copies of a smaller packing
and charge the cuts that separate the new rectangles.

\begin{lemma}[One construction step]\label{l:step}
For every integer $C\ge2$ and $N=C^G$, there is a packing $\F'$  such that
\[
 |\F'|=N(2n+G),\qquad g(\F')\le 2NG+NG/C .
\]
\end{lemma}
The construction uses $N$ groups of tall rectangles. Each group is accompanied by two copies of $\F$. The copies together can contribute at most $2NG$ selected rectangles. To establish the lemma, we show that selecting tall rectangles forces an almost equal loss from this contribution.

\begin{proof}[Proof of Lemma~\ref{l:step}]
We partition the ordered set $\{1,\ldots,N\}$ recursively into $C$ equal consecutive blocks until reaching singletons. Number the levels from zero at the singletons to $G$ at the root, so a level-$h$ block has $C^h$ indices. We assign each block $B$ a closed interval $I_B=[\ell_B,r_B]$. For each parent we choose an interval $I_B^0=[\ell_B^0,r_B^0]$ strictly inside $I_B$, and place its children's closed intervals disjointly, in order, strictly inside $I_B^0$.

\step{Bands and copy boxes}
In singleton interval $i$, we place $G$ rectangles side by side strictly inside its horizontal range, all with the same vertical span $[d_i,t_i]$, where $d_i<0<t_i$. These $G$ rectangles constitute \emph{band $i$}. We choose both $d_i$ and $t_i$ strictly decreasing with $i$. We add an upper box $U_i$ extending rightward from the gap between the band and the right endpoint of its singleton interval to the right endpoint of the root. Similarly, a lower box $L_i$ extends leftward from the opposite gap to the left endpoint of the root. We use a positive-height interval strictly inside $(t_{i+1},t_i)$ for $U_i$ and inside $(d_i,d_{i-1})$ for $L_i$, with $t_{N+1}=d_0=0$. All boxes have disjoint height ranges. Since the band tops decrease, $U_i$ passes above every band to its right. Likewise $L_i$ passes below every band to its left. Both boxes miss band $i$ and lie within the vertical span of every tall rectangle in that band (Figure~\ref{fig:bands}).

\begin{center}\begin{minipage}{.94\linewidth}\centering
\begin{fitfigure}
\begin{tikzpicture}[x=.99cm,y=.34cm,font=\small]
\draw[black!50,dotted] (0,0)--(10.2,0) node[right] {$y=0$};
\foreach \i/\x in {1/1.5,2/3.8,3/6.1,4/8.4}{
 \filldraw[draw=ink!65,fill=ink!7] ({\x+.27},{4.2-\i}) rectangle (10,{4.78-\i});
 \filldraw[draw=ink!65,fill=ink!7] (0,{-\i+.2}) rectangle ({\x-.27},{-\i+.78});
 \draw[target] ({\x-.16},{-\i}) rectangle ({\x-.03},{5-\i});
 \draw[target] ({\x+.03},{-\i}) rectangle ({\x+.16},{5-\i});
}
\draw[slice] (5,-4.05)--(5,4.05);
\fill (1.40,0) circle (1.5pt) (8.50,0) circle (1.5pt);
\node[above left] at (1.36,0) {$i$}; \node[below right] at (8.5,0.1) {$j$};
\node[right] at (10,3.48) {$U_i$}; \node[left] at (0,-3.5) {$L_j$};
\end{tikzpicture}
\end{fitfigure}
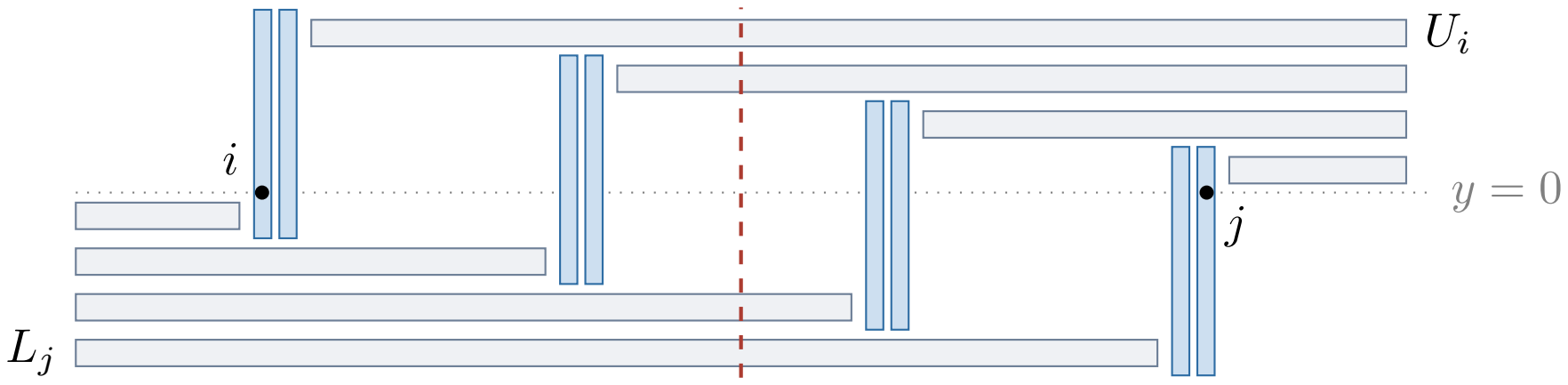
\fig{fig:bands}{Four bands, with two tall rectangles per band. Each shaded horizontal box contains one copy, omitted here. A vertical cut separating the outer marks reaches the full heights of $U_i$ and $L_j$.}
\end{minipage}\end{center}

\step{Placing the intervals}
For each ancestor $B$ of singleton $i$, we write $A$ for the child containing $i$. We designate $[r_A,r_B^0]$ in $U_i$ and $[\ell_B^0,\ell_A]$ in $L_i$. Each has positive length. On either side, consecutive designated intervals are separated by the gap between an endpoint of $I_B^0$ and the corresponding endpoint of $I_B$. Thus each box contains $G$ disjoint intervals, one per level. We place one copy in each box with the intervals of Lemma~\ref{l:interval} at these positions. The packing consists of $NG$ tall rectangles and $2Nn$ rectangles in copies.

\step{The cut associated with a block}
We fix a separable selection and its cutting tree. In each band containing a selected tall rectangle, we mark an interior point of one such rectangle on $y=0$. We write $s$ for the number of marked bands. For a block $B$ with at least two marks, we consider the first cut putting its leftmost and rightmost marks in different children. Their equal heights force a vertical cut at an $x$-coordinate $x$ strictly between them, hence inside $I_B^0$. The piece contains the segment joining the extreme marks and hence every
mark between them. The rectangle containing each mark is selected, so no
earlier cut meets its interior. Since the mark is interior to the rectangle,
the entire rectangle lies in the same piece. The piece thus spans the full
heights of both boxes belonging to each marked band in $B$. The vertical
cut spans this height wherever its $x$-coordinate lies in a box.

\step{Counting losses}
If $x$ lies to the right of the child interval $I_A$ containing mark $i$, then $r_A<x<r_B^0$. The cut therefore traverses $U_i$ through the interior of its designated interval for $B$. If $x$ lies to the left, it traverses the corresponding interval in $L_i$. In either case the vertical line at $x$ misses every selected rectangle interior in that copy, since any such intersection would occur on the actual cut segment. We count one loss for this band and level.

\begin{center}\begin{minipage}{.92\linewidth}\centering
\begin{fitfigure}
\begin{tikzpicture}[x=.95cm,y=.54cm,font=\small]
\draw[ink] (0,2.3)--(10,2.3) node[right] {$I_B$};
\draw[ink] (.5,1.79)--(9.5,1.79) node[right] {$I_B^0$};
\foreach \y/\a/\b in {2.3/0/10,1.79/.5/9.5}
  \draw[ink] (\a,{\y-.12})--(\a,{\y+.12}) (\b,{\y-.12})--(\b,{\y+.12});
\foreach \a/\b in {1/2.7,3.45/6.3,7.15/9.12}
  \draw[container,fill=ink!7] (\a,.98) rectangle (\b,1.36);
\fill (1.62,1.17) circle (1.5pt) (8.55,1.17) circle (1.5pt);
\node[below] at (1.62,1.0) {$i$}; \node[below] at (8.55,1.0) {$j$};
\draw[blueedge,line width=1.6pt] (2.7,.17)--(9.5,.17) node[right,black] {in $U_i$};
\draw[blueedge,line width=1.6pt] (.5,-.45)--(7.15,-.45) node[right,black] {in $L_j$};
\draw[slice] (4.8,-.65)--(4.8,2.48) node[above,black] {$x$};
\end{tikzpicture}
\end{fitfigure}
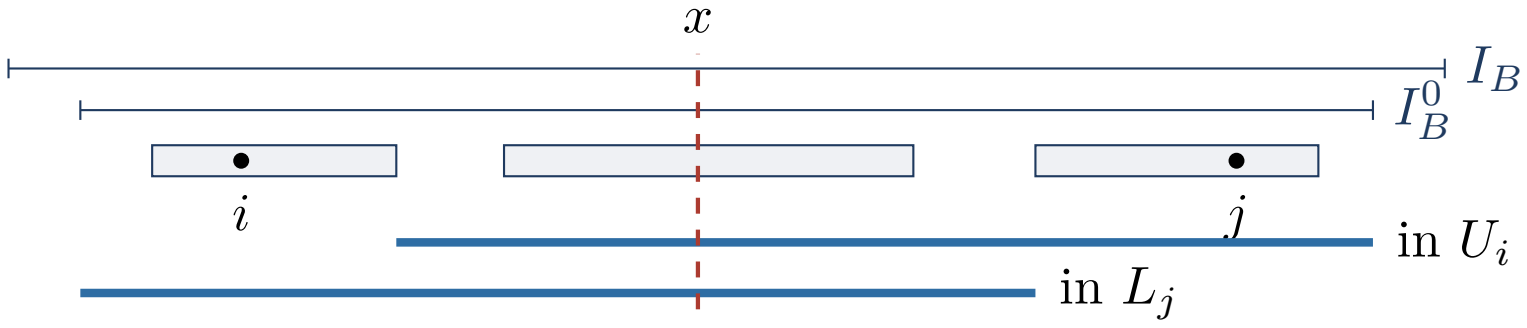
\fig{fig:intervals}{The dashed cut lies in the middle child's interval. It crosses the designated interval for every mark in either of the other two children, on the side facing the cut.}
\end{minipage}\end{center}

At most one child interval contains $x$, as in Figure~\ref{fig:intervals}.
For a block of $C^h$ bands at level $h$, at most $C^{h-1}$ marked bands therefore fail to yield a loss. This also holds for blocks with zero or one mark. Summing over the $N/C^h$ blocks gives at least $s-N/C$ losses at
that level. A copy belongs to a single band, and the interval charged at
level $h$ is the one designated for its unique level-$h$ ancestor. The
intervals designated at different levels in that copy are disjoint.
Thus all $G$ levels together charge at least $Gs-NG/C$ distinct
copy--interval pairs. Lemma~\ref{l:interval} bounds the contribution
from each copy by $G$ minus its number of charged intervals. At most
$Gs$ tall rectangles were selected. The whole selection has size at most
$2NG-(Gs-NG/C)+Gs=2NG+NG/C$.
\end{proof}

\subsection{Iteration and arbitrary input sizes}

We iterate the construction starting from a single rectangle. We use
disjoint copies of an intermediate packing to reach any input size.

\begin{theorem}[Existential upper bound]\label{th:upper}
For each integer $n\ge2$ there is a packing $\F$ of size $n$ with $g(\F)=O(n/\log^* n)$.
\end{theorem}
\begin{proof}
Starting from a singleton, we write $n_t$ for the size and $G_t$ for the optimum after $t$ steps and set $r_t=n_t/G_t$. At step $t$ we use $C=\lceil2r_t+1\rceil$. Lemma~\ref{l:step} gives
\[
 r_{t+1}\ge\frac{r_t+1/2}{1+1/(2C)}\ge r_t+\tfrac14 .
\]
Hence $r_t\ge1+t/4$. Since $\ln C\le2r_t$, the number of bands
satisfies $C^{G_t}\le e^{2r_tG_t}=e^{2n_t}$. The construction uses
$2n_t+G_t\le3n_t$ rectangles per band and its copies. Thus
$n_{t+1}\le3n_t e^{2n_t}$ and $8n_{t+1}\le e^{8n_t}$. Taking iterated
logarithms gives $\log^*(8n_t)\le t+\log^*8=t+2$.

For a prescribed $n$, we choose $t$ such that $n_t\le n<n_{t+1}$. The sizes grow strictly and without bound. We place $\lfloor n/n_t\rfloor$ disjoint copies of the stage-$t$ packing and, if needed, a subset of one more copy to reach size $n$. A separable selection restricts to at most $G_t$ members per copy. Since $\lceil n/n_t\rceil\le2n/n_t$ and $\log^* n\le t+3$, the resulting optimum is at most $2n/r_t\le 8n/(t+4)\le8n/\log^*n$.
\end{proof}

The lower and upper bounds together determine the worst-case number
of rectangles we can separate.

\begin{theorem}[Tight bound for guillotine separation]\label{th:main}
There are absolute constants $a,b>0$ such that, for every integer $n\ge2$,
\[
 a\,\frac{n}{\log^* n}\le f(n)\le b\,\frac{n}{\log^* n}.
\]
\end{theorem}
\begin{proof}
We combine Theorems~\ref{th:lower} and~\ref{th:upper}.
\end{proof}

\section{Approximation algorithm}\label{sec:algorithm}

\subsection{The dynamic program}
The input is a family $\mathcal R$ of $n$ axis-parallel rectangles, which
may overlap, and $\OPT$ is the maximum size of a packing in $\mathcal R$.
By coordinate normalization, all side coordinates are integers in
$\{1,\ldots,2n\}$. The vertical and horizontal lines through the sides form
the \emph{grid}. A \emph{state} is a rectangle $Q$ whose sides lie on grid
lines. We write $\mathcal R_Q$ for the set of rectangles of $\mathcal R$
contained in $Q$ and $a(Q)$ for the maximum size of a packing in
$\mathcal R_Q$. The \emph{root} $Q_0$ is the bounding rectangle of
$\mathcal R$, so $a(Q_0)=\OPT$.

\step{Parameters}
If $n\le1$, we return $\mathcal R$. Otherwise, for a fixed $\varepsilon>0$,
we set $\eta=1-\sqrt{2/(2+\varepsilon)}$, so that
$(1-\eta)^2/2=1/(2+\varepsilon)$. We also set $L=\lceil\log_{3/2}n\rceil$
and define the \emph{leaf budget}
$k=\min\{n,\lceil C_0(L/\eta)^9\rceil\}$, where $C_0$ is a sufficiently
large absolute constant. For fixed $\varepsilon$, $k$ is polylogarithmic in~$n$.

\step{The main algorithm}
The algorithm is the recursive procedure $\Solve$ in
Figure~\ref{fig:solve}, called on the root and memoized, so that each state is solved only once. For a state $Q$,
$\Solve(Q)$ returns a packing in $\mathcal R_Q$ by choosing the larger of two
kinds of solutions (Figure~\ref{fig:choices}). It can \emph{stop} at $Q$
and take the packing returned by a subroutine $\Stop(Q)$, which contains at
most $k$ rectangles and is described below. Or it can \emph{split} $Q$ along
a grid line through its interior into two states $Q_1,Q_2$ and take
$\Solve(Q_1)\cup\Solve(Q_2)$. This union is a packing, because the
rectangles of $\mathcal R_{Q_1}$ and of $\mathcal R_{Q_2}$ lie on opposite
sides of the cut. Rectangles crossing the cut are lost. Thus $\Solve$
optimizes over guillotine cutting trees with grid cuts whose leaves are
solved by $\Stop$.

\begin{center}\begin{minipage}{\linewidth}\centering
\fcolorbox{black!30}{black!6}{\begin{minipage}{\dimexpr\linewidth-2\fboxsep-2\fboxrule\relax}\small
\begin{tabbing}
\hspace{1.6em}\=\hspace{1.6em}\=\kill
\textbf{Procedure} $\Solve(Q)$ \quad (memoized; the output is $\Solve(Q_0)$)\\
\> $I\gets\Stop(Q)$\\
\> \textbf{for each} grid line through the interior of $Q$ \textbf{do}\\
\>\> Cut $Q$ along the line into $Q_1,Q_2$. Set $J\gets\Solve(Q_1)\cup\Solve(Q_2)$.\\
\>\> \textbf{if} $|J|>|I|$ \textbf{then} $I\gets J$\\
\> \textbf{return} $I$
\end{tabbing}
\end{minipage}}
\captionof{figure}{The main algorithm $\Solve$, a memoized recursion over states. The output is $\Solve(Q_0)$.}
\label{fig:solve}
\end{minipage}\end{center}

\begin{center}\begin{minipage}{\linewidth}\centering
\begin{fitfigure}
\begin{tikzpicture}[x=.95cm,y=.75cm,font=\small,
    frame/.style={draw=black!65,line width=.65pt},
    available/.style={draw=algblue!48,line width=.6pt},
    kept/.style={draw=algblue,fill=algblue!18,line width=.8pt},
    crossed/.style={draw=algred,densely dashed,line width=.75pt},
    cut/.style={draw=algred,line width=.85pt}]
  \begin{scope}
    \node[anchor=south west,font=\small\bfseries,inner sep=0pt]
      at (0,3.57) {Stopping in \(Q\)};
    \draw[frame] (0,0) rectangle (6.35,3.34);
    \foreach \xl/\yb/\xr/\yt in {.73/.48/2.11/1.14,2.38/1.44/3.97/1.97,
      4.18/.46/5.53/1.1}
      \draw[kept] (\xl,\yb) rectangle (\xr,\yt);
    \draw[available] (1.65,2.14) rectangle (3.16,2.68);
    \draw[available] (4.46,2.1) rectangle (5.77,2.66);
    \node[anchor=north,inner sep=1pt] at (3.175,-.19) {\(3\) rectangles};
  \end{scope}
  \begin{scope}[xshift=7.25cm]
    \node[anchor=south west,font=\small\bfseries,inner sep=0pt]
      at (0,3.57) {Splitting \(Q\) at a grid line};
    \draw[frame] (0,0) rectangle (6.35,3.34);
    \foreach \xl/\yb/\xr/\yt in {.73/.48/2.11/1.14,1.65/2.14/3.16/2.68,
      4.18/.46/5.53/1.1,4.46/2.1/5.77/2.66}
      \draw[kept] (\xl,\yb) rectangle (\xr,\yt);
    \draw[crossed] (2.38,1.44) rectangle (3.97,1.97);
    \draw[cut] (3.16,0) -- (3.16,3.34);
    \node at (1.58,3.02) {\(Q_1\)};
    \node at (4.75,3.02) {\(Q_2\)};
    \node[anchor=north,inner sep=1pt] at (3.175,-.19)
      {\(2+2=4\) rectangles};
  \end{scope}
\end{tikzpicture}
\end{fitfigure}

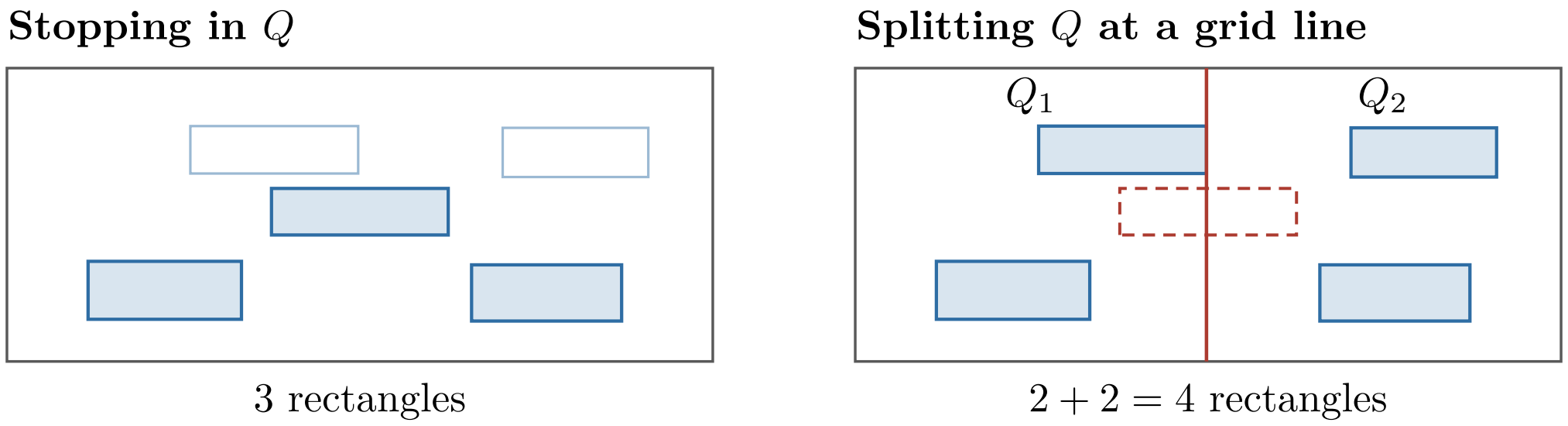
\captionof{figure}{The same state with an illustrative leaf budget of three. A leaf can keep three
rectangles. The vertical grid cut keeps four, two in each child. The dashed rectangle crosses the cut.}
\label{fig:choices}
\end{minipage}\end{center}

\subsection{The stopping routine}
$\Stop(Q)$ returns a packing in $\mathcal R_Q$ whose size lies between
$(1-\eta)\min\{k,a(Q)\}$ and $k$. It uses two known results,
stated here for $\rho=\eta/2$.
\begin{enumerate}
\item \emph{Grouping} (Grandoni, Kratsch, and Wiese~\cite{gkw}). If every
rectangle of a packing $I$ contains a vertex of a given grid in its interior,
we can keep $(1-\rho)|I|$ rectangles of $I$ and partition them into groups of
at most $c=O(\rho^{-8})$ rectangles each, such that rectangles from distinct
groups never meet the interior of a common grid cell.
\item \emph{Approximation scheme} (Adamaszek and Wiese~\cite{aw}). Among any
$u$ rectangles, one can find a packing of at least $1-\rho$ times the
maximum size in $2^{((\log u)/\rho)^{O(1)}}$ time.
\end{enumerate}

Let $K=\min\{k,|\mathcal R_Q|\}$. $\Stop(Q)$ first runs a greedy sweep on
each axis. The vertical sweep repeatedly takes a remaining rectangle whose
$x$-projection has the smallest right endpoint $r$, draws the vertical line
$x=r-\tfrac12$, and removes all remaining rectangles crossed by this line.
Since the coordinates are integers, the rectangles taken have disjoint
$x$-projections and hence form a packing. The horizontal sweep is analogous.
If a sweep takes $K$ rectangles, $\Stop$ returns them, which suffices because
$K\ge\min\{k,a(Q)\}$. Otherwise each sweep draws fewer than $K$ lines, and
every rectangle of $\mathcal R_Q$ is crossed by a line of each sweep. These
lines and the sides of $Q$ form the \emph{local grid}, and every rectangle of
$\mathcal R_Q$ contains a vertex of the local grid in its interior. The
local grid cells that meet the interior of a rectangle form a rectangular
\emph{block}. $\Stop$ then considers every union $S$ of at most $c$ blocks,
finds by brute force a largest packing $U_S$ of at most $c$ rectangles of
$\mathcal R_Q$ contained in $S$, and collects all these rectangles in a list
$U$. Finally, it runs the approximation scheme on $U$ and returns the packing
found, keeping at most $K$ of its rectangles. Figure~\ref{fig:stop}
summarizes these steps.

\begin{center}\begin{minipage}{\linewidth}\centering
\fcolorbox{black!30}{black!6}{\begin{minipage}{\dimexpr\linewidth-2\fboxsep-2\fboxrule\relax}\small
\begin{tabbing}
\hspace{1.6em}\=\hspace{1.6em}\=\kill
\textbf{Procedure} $\Stop(Q)$\\
\> \textbf{if} $\mathcal R_Q=\varnothing$ \textbf{then return} $\varnothing$\\
\> Run the two sweeps. \textbf{if} either takes $K$ rectangles \textbf{then return} them\\
\> Form the local grid from the sweep lines and the sides of $Q$. Set $U\gets\varnothing$.\\
\> \textbf{for each} union $S$ of at most $c$ blocks of the local grid \textbf{do}\\
\>\> Add to $U$ a largest packing $U_S$ of at most $c$ rectangles of $\mathcal R_Q$ contained in $S$.\\
\> Run the approximation scheme on $U$. \textbf{return} its packing, trimmed to $K$ rectangles.
\end{tabbing}
\end{minipage}}
\captionof{figure}{The subroutine $\Stop$, which computes the packing kept when $\Solve$ stops at $Q$.}
\label{fig:stop}
\end{minipage}\end{center}

To see the guarantee, take a packing $I$ of $t=\min\{k,a(Q)\}$ rectangles
of $\mathcal R_Q$ and apply the grouping result with the local grid. The
cells met by the rectangles of a group form a union $S$ of at most $c$
blocks, and $U_S$ is at least as large as the group. Distinct groups use
disjoint cells, so the sets $U_S$ of all groups together form a packing in
$U$ of at least $(1-\rho)t$ rectangles. Other sets $U_S$ may overlap these,
which is why $\Stop$ ends with the approximation scheme. It keeps at least
$(1-\rho)^2t\ge(1-\eta)t$ rectangles.

The leaf budget keeps this local problem small. The local grid has fewer
than $K\le k$ lines per axis, so there are $k^{O(c)}$ unions $S$, each
handled in $n^{O(c)}$ time, and $|U|\le k^{O(c)}$. As
$\log k=O_\varepsilon(\log\log n)$, the approximation scheme takes
$\exp((\log\log n)^{O_\varepsilon(1)})=n^{o(1)}$ time on $U$. With $O(n^4)$
states and $O(n)$ cuts per state, the whole algorithm takes polynomial time,
namely $n^{O(\varepsilon^{-8})}$ for $0<\varepsilon\le1$.

\begin{theorem}[Rectangular dynamic program]\label{thm:main}
For every fixed $\varepsilon>0$, $\Solve(Q_0)$ is a packing of at least
$\OPT/(2+\varepsilon)$ rectangles, computed in polynomial time.
\end{theorem}

\subsection{Overview of the approximation analysis}
The running time was bounded above. The ratio follows from a structural fact. \emph{Every packing $P$ of
$m$ rectangles of $\mathcal R$ has a guillotine cutting tree with cuts on
grid lines that keeps at least $(1-\eta)m/2$ rectangles of $P$ intact, with
at most $k$ of them in each leaf.} Apply this to an optimum packing. A leaf
$Q$ of the tree with $s_Q$ kept rectangles has $s_Q\le\min\{k,a(Q)\}$, so
$\Stop(Q)$ returns at least $(1-\eta)s_Q$ rectangles. As $\Solve$ tries the
cuts of the tree, induction gives
$|\Solve(Q_0)|\ge(1-\eta)\sum_Q s_Q\ge(1-\eta)^2\OPT/2=\OPT/(2+\varepsilon)$.

To find such a tree, we use a third result of Adamaszek and
Wiese~\cite{aw}. For $0<\delta<1/5$, every packing of $s>3$ rectangles has a
\emph{balanced separator}: an axis-parallel polygon with
$\ell=O(\delta^{-4})$ edges whose boundary crosses the interiors of
$O(\delta s)$ rectangles, while at most $2s/3$ of the other rectangles lie
inside and at most $2s/3$ outside. Divide $P$ recursively by such
separators with $\delta=\Theta(\eta/L)$, discarding the crossed rectangles,
until each part has at most $k$ rectangles. The parts shrink by a factor
$2/3$, so there are at most $L$ levels and $O(\delta L\cdot m)\le\eta m/2$
discarded rectangles.

A separator is not a guillotine cut, so we implement the recursion in two
ways. In the first tree, each current piece is cut horizontally at the
heights of all separator vertices, and each resulting strip is then cut
along the vertical separator edges crossing it. Each final piece lies on one
side of the separator and continues with that part. The second tree
exchanges the axes. The second-stage cuts follow separator edges, so a
surviving rectangle is cut in the first tree only by a horizontal line and
in the second only by a vertical line, each from a separator of a part
containing it. If it is cut in both trees, its interior contains the
crossing of these two lines. A point is interior to at most one rectangle
of $P$. There are $O(m/k)$ parts that are divided further. Each lies inside at
most $L$ of them, counting itself, and the separators of two such nested
parts give $O(\ell^2)$ crossings. Hence
at most $O(m\cdot L\ell^2/k)=O(\eta m/C_0)$ rectangles are cut in both
trees. For $C_0$ large, together with the discarded rectangles this is at
most $\eta m$, so at least $(1-\eta)m$ rectangles survive in at least one
tree, and the better tree keeps at least $(1-\eta)m/2$. Rounding its cuts
down to grid lines keeps these rectangles intact, since their sides lie on
grid lines. This is where the factor $2$ is lost: we can only guarantee that
one of the two trees keeps half of the surviving rectangles.

Lemmas~\ref{l:stop} and~\ref{l:certificate} give the full proofs.
Section~\ref{sec:cubic-capacity} shows that the budget
$k=O_\varepsilon(\log^3 n)$ also suffices.

\subsection{Constructing the leaf candidate list}
\step{The piercing sweeps}
In the vertical sweep, choose a remaining open $x$-projection with the smallest right
endpoint $r$. Save its rectangle, record the line $x=r-\tfrac12$, and remove every
remaining interval containing that point. Since the endpoints are integers and all remaining
right endpoints are at least $r$, these are exactly the intervals intersecting the chosen one.
The saved rectangles therefore have disjoint open $x$-projections. Stop on reaching $K$
rectangles or exhausting the list. Figure~\ref{fig:sweep} shows two steps. The horizontal sweep starts afresh with the open $y$-projections.
If both sweeps exhaust their lists before reaching $K$, each contributes at most $K-1$
lines and pierces every candidate. The local grid then has at most $K$ rows and $K$ columns.

\begin{center}
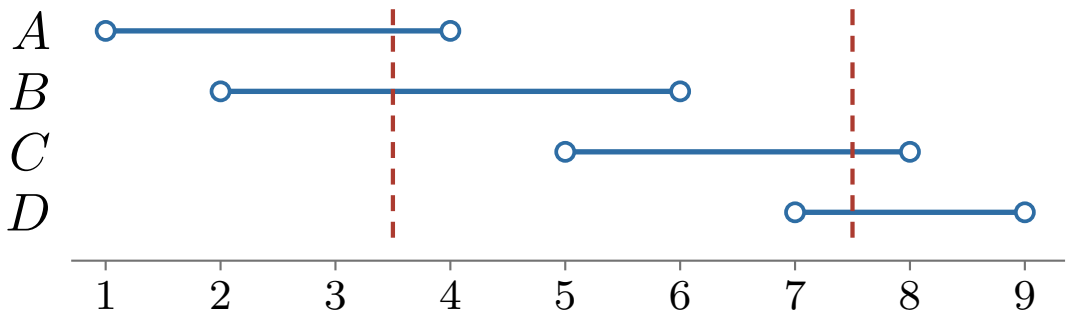
\begin{minipage}{\linewidth}\centering
\begin{tikzpicture}[x=.76cm,y=.40cm,font=\small]
\foreach \a/\b/\h/\name in {1/4/3/A,2/6/2/B,5/8/1/C,7/9/0/D}{
  \draw[algblue,line width=1pt] (\a,\h) -- (\b,\h);
  \foreach \p in {\a,\b} \draw[algblue,fill=white,line width=.7pt] (\p,\h) circle[radius=1.7pt];
  \node[anchor=east] at (.7,\h) {$\name$};}
\foreach \p in {3.5,7.5} \draw[algred,densely dashed,thick] (\p,-.42) -- (\p,3.50);
\draw[black!55] (.7,-.8) -- (9.35,-.8);
\foreach \p in {1,...,9} {\draw[black!55] (\p,-.8) -- (\p,-.96);
 \node[anchor=north,inner sep=2pt,font=\scriptsize] at (\p,-.96) {\p};}
\end{tikzpicture}
\captionof{figure}{A vertical sweep, drawn on the $x$-axis. Choosing $A$ pierces $A,B$ at
$x=3.5$. Choosing $C$ next pierces $C,D$ at $x=7.5$. The representatives $A$ and $C$
have disjoint projections.}
\label{fig:sweep}
\end{minipage}\end{center}

\step{From a group to a region}
A rectangle occupies the cells whose interiors meet its interior. These cells form a
rectangular block determined by its first and last row and column. A group of $c$ rectangles
thus occupies a union of at most $c$ blocks. Let $S$ consist of the cells in these blocks,
including their edges and corners. A rectangle lies in $S$ exactly when all the cells it
occupies are among the selected cells. Its sides may lie on the boundary of $S$.
The loop in $\Stop$ enumerates all such $S$, including nonrectangular regions.

For each $S$, let $\mathcal R_S$ consist of the rectangles of $\mathcal R_Q$ contained in $S$.
Test subsets of $\mathcal R_S$ in decreasing order of size, starting at $\min\{c,|\mathcal R_S|\}$.
For each subset, test all pairs for interior overlap. The first subset that passes is
a largest packing up to the cap $c$ and becomes $U_S$. If $\mathcal R_S$ is empty,
$U_S=\varnothing$. For the regions $S_1,\ldots,S_h$ of one grouping, the union
$U_{S_1}\cup\cdots\cup U_{S_h}$ is a packing. These regions use disjoint sets of cells,
so rectangles chosen in different regions have disjoint interiors.

\begin{center}\begin{minipage}{\linewidth}\centering
\begin{fitfigure}
\begin{tikzpicture}[x=.73cm,y=.90cm,font=\small,
    grid line/.style={draw=black!42,densely dotted,line width=.6pt},
    frame/.style={draw=black!65,line width=.65pt},
    first boundary/.style={draw=algblue,line width=.85pt},
    second boundary/.style={draw=algtan!38!black,line width=.85pt},
    benchmark/.style={densely dashed,fill=white,fill opacity=.45,line width=.8pt},
    first replacement/.style={draw=algblue,fill=bluefill,line width=.8pt},
    second replacement/.style={draw=algtan!38!black,fill=algtan,line width=.8pt},
    heading/.style={anchor=south,font=\small\bfseries,inner sep=0pt}]
  \def\firstregion{(0,0) -- (2.91,0) -- (2.91,1.49) --
    (4.22,1.49) -- (4.22,3.34) -- (0,3.34) -- cycle}
  \def\secondregion{(2.91,0) rectangle (5.4,1.49)}
  \foreach \offset/\panel/\headingtext in
      {0/0/{(a) Benchmark groups},6.2/1/{(b) Replacement in $S_1$},
       12.4/2/{(c) Combined replacements}} {
    \begin{scope}[shift={(\offset,0)}]
      \node[heading] at (2.7,3.62) {\headingtext};
      \fill[algblue!10] \firstregion;
      \ifnum\panel=1\relax\else
        \fill[algtan!48] \secondregion;
      \fi
      \foreach \xx in {1.39,2.91,4.22}
        \draw[grid line] (\xx,0) -- (\xx,3.34);
      \foreach \yy in {1.01,1.49,2.68}
        \draw[grid line] (0,\yy) -- (5.4,\yy);
      \draw[frame] (0,0) rectangle (5.4,3.34);
      \draw[first boundary] \firstregion;
      \ifnum\panel=1\relax\else
        \draw[second boundary] \secondregion;
        \node[text=algtan!38!black] at (5.03,.29) {$S_2$};
      \fi
      \node[text=algblue] at (2.10,.44) {$S_1$};

      \ifnum\panel=0\relax
        \foreach \xl/\yb/\xr/\yt in
            {.45/.40/1.54/1.74,1.90/1.62/3.10/2.84,.30/2.39/1.62/2.91}
          \draw[benchmark,draw=algblue] (\xl,\yb) rectangle (\xr,\yt);
        \draw[benchmark,draw=algtan!38!black] (3.65,.55) rectangle (4.91,1.30);
        \node at (2.7,-.39) {$G_1$ and $G_2$};
      \else
        \foreach \xl/\yb/\xr/\yt in
            {.68/1.23/2.17/1.59,1.90/1.62/3.10/2.84,.30/2.39/1.62/2.91}
          \draw[first replacement] (\xl,\yb) rectangle (\xr,\yt);
        \ifnum\panel=1\relax
          \node at (2.7,-.39) {$U_{S_1}$};
        \else
          \draw[second replacement] (3.18,.33) rectangle (4.40,1.16);
          \node at (2.7,-.39) {$U_{S_1}\cup U_{S_2}$};
        \fi
      \fi
    \end{scope}
  }
\end{tikzpicture}
\end{fitfigure}

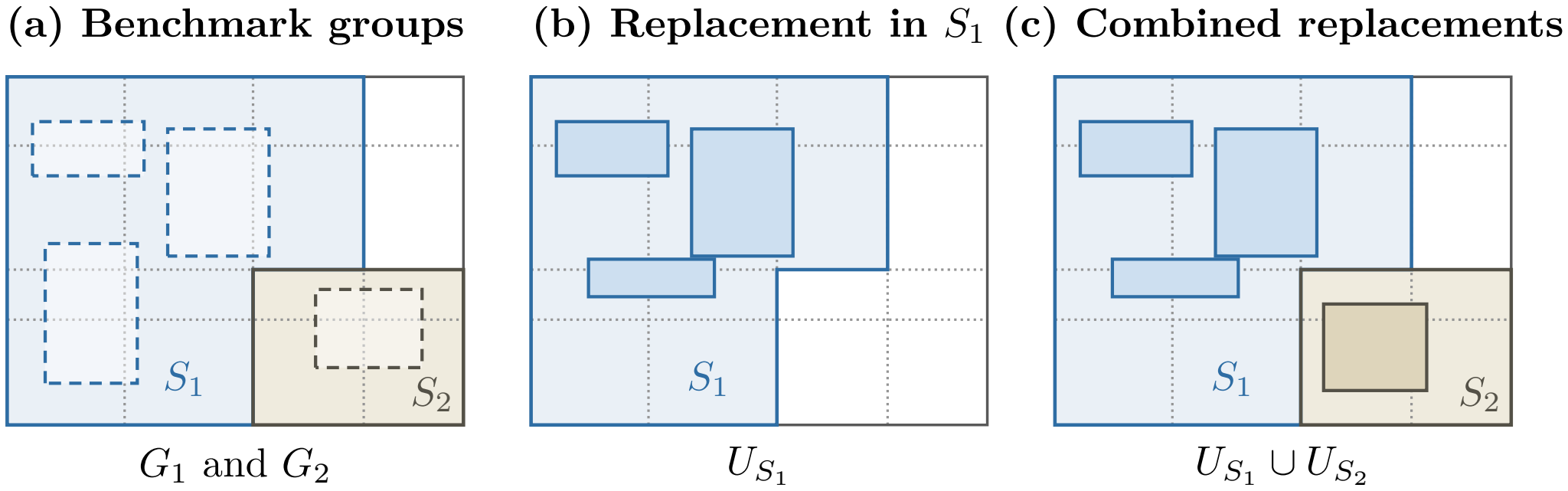
\captionof{figure}{The dashed rectangles form two possible groups on the local grid.
The first occupies an L-shaped region $S_1$. Replacing each group by a best small packing
in its own region preserves independence across the two regions.}
\label{fig:groups}
\end{minipage}\end{center}

The compatible replacements
in Figure~\ref{fig:groups} all occur in $U$. The loop also visits other regions that overlap
$S_1$ or $S_2$, and their rectangles can conflict with these replacements. The final
Adamaszek--Wiese call selects an independent set from the entire list.

\subsection{The two results used at a stop}
Write $\alpha(\mathcal A)$ for the maximum cardinality of a packing in a family $\mathcal A$.
The first theorem gives the sweep and the grouping property
of Grandoni, Kratsch, and Wiese.

\begin{theorem}[Grandoni--Kratsch--Wiese {\cite[Lemma~5 and proof of Lemma~7]{gkw}}]
\label{thm:gkw}
Fix $0<\rho<1$.
\begin{enumerate}
\item For a family of rectangles and threshold $K\ge1$, a polynomial-time sweep returns
$K$ rectangles with disjoint open $x$-projections or at most $K-1$ vertical lines piercing every
rectangle interior. The same holds with the axes exchanged.
\item Let $I$ be a packing in which every rectangle contains a vertex of the given
rectangular grid in its interior. We can retain at least $(1-\rho)|I|$ rectangles and
partition them into groups of at most $c=O(\rho^{-8})$ rectangles each. If the interiors
of two retained rectangles both meet the interior of the same grid cell, the two
rectangles belong to the same group.
\end{enumerate}

\end{theorem}

The Adamaszek--Wiese scheme also handles rectangles with positive weights, which
we use in Section~\ref{sec:weighted}.

\begin{theorem}[Adamaszek--Wiese {\cite[Proposition 2 and Theorem 14]{aw}}]
\label{thm:aw}
Given a family $\mathcal A$ of $u\ge1$ axis-parallel rectangles and $0<\rho<1$, one
can find an independent set of at least $(1-\rho)\alpha(\mathcal A)$ rectangles in time
$2^{((\log u)/\rho)^{O(1)}}$ in the arithmetic model.
With positive weights, the same running time gives a packing of weight at least
$1-\rho$ times the maximum packing weight.
\end{theorem}

\begin{lemma}[Stopping guarantee]\label{l:stop}
For every state $Q$ and integer budget $k\ge1$, $\Stop(Q)$ returns an independent
set of size between $(1-\eta)\min\{k,a(Q)\}$ and $k$ in time
\[
 n^{O(\eta^{-8})}+\exp\!\bigl((\log k)^{O_\eta(1)}\bigr).
\]
For fixed $\varepsilon>0$, take $\eta=1-\sqrt{2/(2+\varepsilon)}$. With this choice of $\eta$
and the budget $k=O_\varepsilon(\log^9 n)$, the running time is polynomial in $n$.
\end{lemma}
\begin{proof}
An empty state and a sweep returning $K$ rectangles satisfy the claim immediately.
Otherwise take a benchmark packing $I$ of size $t=\min\{k,a(Q)\}$.
Both sets of piercing lines hit every rectangle, so each rectangle of $I$ contains a grid vertex.
Apply the grouping statement of Theorem~\ref{thm:gkw} with $\rho=\eta/2$.
For every retained group $\Gamma$, its region $S_\Gamma$ occurs in the loop. Since $\Gamma$ is a
packing of at most $c$ rectangles in $S_\Gamma$, the local enumeration gives
$|U_{S_\Gamma}|\ge|\Gamma|$. If two replacements from distinct groups overlapped in their interiors, the overlap would
contain a point off the grid lines, in a cell occupied by both groups. Hence the replacements are compatible. Thus $\alpha(U)\ge(1-\rho)t$. By Theorem~\ref{thm:aw} the computed set has size at least
\[
 (1-\rho)\alpha(U)\ \ge\ (1-\rho)^2t
 \ \ge\ (1-2\rho)t\ =\ (1-\eta)t .
\]
Trimming to $K\ge t$ preserves this guarantee.

The local grid has $O(K^4)$ rectangular blocks, so the loop examines
$(1+K)^{O(c)}$ possible regions. In each region, testing all subsets of at most $c$
rectangles takes $n^{O(c)}$ time, with at most $\binom{c}{2}$ pairwise tests per subset.
Since $K\le n$ and $c=O(\eta^{-8})$, constructing the entire list takes
$n^{O(\eta^{-8})}$ time. Each region contributes at most $c$ rectangles, so
$u=|U|\le(1+k)^{O(c)}$. Substituting this list size and $\rho=\eta/2$ into
Theorem~\ref{thm:aw} gives $\exp((\log k)^{O_\eta(1)})$ time for the final call.
With the stated budget, $\log k=O_\varepsilon(\log\log n)$, and every fixed power of
$\log\log n$ is $o(\log n)$. Thus the final call takes $n^{o(1)}$ time for fixed $\varepsilon$.
\end{proof}

\subsection{A guillotine tree that retains nearly half a packing}
Starting with a packing of $m$ rectangles, we use balanced separators to divide it
recursively until each group has at most $k$ rectangles. We build two guillotine trees
from the same separators. At each separator, one tree makes the horizontal cuts first
and the other makes the vertical cuts first. We show that at least $(1-\eta)m$ rectangles
survive intact in one or both trees, so one tree retains at least $(1-\eta)m/2$ rectangles.
The dynamic program can follow that tree because it tries every grid cut.

\begin{theorem}[Balanced cut, Adamaszek--Wiese {\cite[Definition 3 and Lemma 13]{aw}}]
\label{thm:cut}
Let a packing have total weight $W>0$ and every rectangle have weight less than $W/3$.
For $0<\delta<1/5$ there is an orthogonal polygon with $O(\delta^{-4})$ edges whose
boundary meets rectangle interiors of total weight $O(\delta W)$. On each side the surviving
rectangles have total weight at most $2W/3$.
\end{theorem}

\begin{lemma}[Guillotine partition]\label{l:certificate}
There is an absolute constant $C_0$ such that, for every $0<\eta<1$, every packing of $m\le n$
rectangles admits a guillotine tree on the input grid retaining at least $(1-\eta)m/2$
designated rectangles. Each is wholly contained in a leaf, and each leaf has at most
$k=\min\{n,\lceil C_0(L/\eta)^9\rceil\}$ designated rectangles, where $L=\lceil\log_{3/2}n\rceil$.
\end{lemma}
\begin{proof}
Take $\delta=d\eta/L$ for a sufficiently small absolute $d>0$, and let
$\ell=O(\delta^{-4})$ bound the number of edges in Theorem~\ref{thm:cut}.
At a node of size $s>k$, use that theorem with unit weights, discard the rectangles
crossed by the boundary, and recurse on the two sides. If $k=n$ the root is already a leaf.
Otherwise take $C_0$ large enough that $k\ge3$ and hence $1<s/3$ at every internal node.
Children have size at most $2s/3$. The tree has at most $L$ internal levels, and the
sizes at each level sum to at most $m$. The boundary losses total $O(\delta Lm)$.

In the horizontal-first implementation, split each current rectangular piece at the
heights of all separator vertices in its vertical range. In each strip cut at the vertical
separator edges meeting its interior. Each such edge spans the strip wherever it enters the
piece, so every resulting piece lies on one side of the separator up to its boundary.
Route it to that child. The vertical-first implementation exchanges the axes
(Figure~\ref{fig:orders}).
\begin{center}\begin{minipage}{\linewidth}\centering
\begin{fitfigure}
\begin{tikzpicture}[x=.87cm,y=.85cm,font=\small,
    sheet border/.style={draw=black!65,line width=.6pt},
    rectangle outline/.style={draw=black!55,fill=white,line width=.5pt},
    separator boundary/.style={draw=algblue,line width=.9pt},
    first cut/.style={draw=black!58,densely dashed,line width=.55pt},
    highlighted cut/.style={draw=algred,dashed,line width=.85pt},
    supporting line/.style={draw=algred,densely dotted,line width=.8pt},
    highlighted rectangle/.style={draw=algred,fill=algtan!55,line width=.8pt}]
  \foreach \offset/\stage/\heading in
      {0/0/{Orthogonal separator},5.25/1/{Horizontal first},10.5/2/{Vertical first}} {
    \begin{scope}[shift={(\offset,0)}]
      \node[anchor=south west,inner sep=0pt,font=\small\bfseries]
        at (0,3.77) {\heading};
      \fill[algblue!12]
        (.8,.65) -- (3.65,.65) -- (3.65,1.62) -- (2.35,1.62)
          -- (2.35,2.78) -- (.8,2.78) -- cycle;
      \foreach \xl/\yb/\xr/\yt in
        {1.03/.84/1.48/1.22,1.44/1.92/2.14/2.42,
         2.64/.98/3.31/1.41,.15/1.87/.59/2.39,4.02/1.01/4.58/1.49}
        \draw[rectangle outline] (\xl,\yb) rectangle (\xr,\yt);
      \draw[highlighted rectangle] (3.22,2.44) rectangle (4.32,3.25);
      \ifcase\stage\relax
        \draw[separator boundary]
          (.8,.65) -- (3.65,.65) -- (3.65,1.62) -- (2.35,1.62)
            -- (2.35,2.78) -- (.8,2.78) -- cycle;
        \draw[supporting line] (2.35,2.78) -- (3.65,2.78) -- (3.65,1.62);
        \node[anchor=south,text=algred,inner sep=2pt] at (1.57,2.78) {\(h\)};
        \node[anchor=west,text=algred,inner sep=2pt] at (3.65,1.18) {\(v\)};
      \or
        \foreach \height in {.65,1.62}
          \draw[first cut] (0,\height) -- (4.8,\height);
        \draw[highlighted cut] (0,2.78) -- (4.8,2.78);
        \draw[separator boundary] (.8,.65) -- (.8,1.62) (.8,1.62) -- (.8,2.78)
          (3.65,.65) -- (3.65,1.62) (2.35,1.62) -- (2.35,2.78);
        \node[anchor=south west,text=algred,inner sep=2pt] at (.02,2.78) {\(h\)};
      \or
        \foreach \abscissa in {.8,2.35}
          \draw[first cut] (\abscissa,0) -- (\abscissa,3.58);
        \draw[highlighted cut] (3.65,0) -- (3.65,3.58);
        \draw[separator boundary] (.8,.65) -- (2.35,.65) (2.35,.65) -- (3.65,.65)
          (.8,2.78) -- (2.35,2.78) (2.35,1.62) -- (3.65,1.62);
        \node[anchor=south west,text=algred,inner sep=2pt] at (3.65,.02) {\(v\)};
      \fi
      \fill[algred] (3.65,2.78) circle[radius=1.45pt];
      \node[anchor=north east,text=algred,inner sep=2pt] at (4.32,3.25) {\(R\)};
      \draw[sheet border] (0,0) rectangle (4.8,3.58);
    \end{scope}
  }
\end{tikzpicture}
\end{fitfigure}

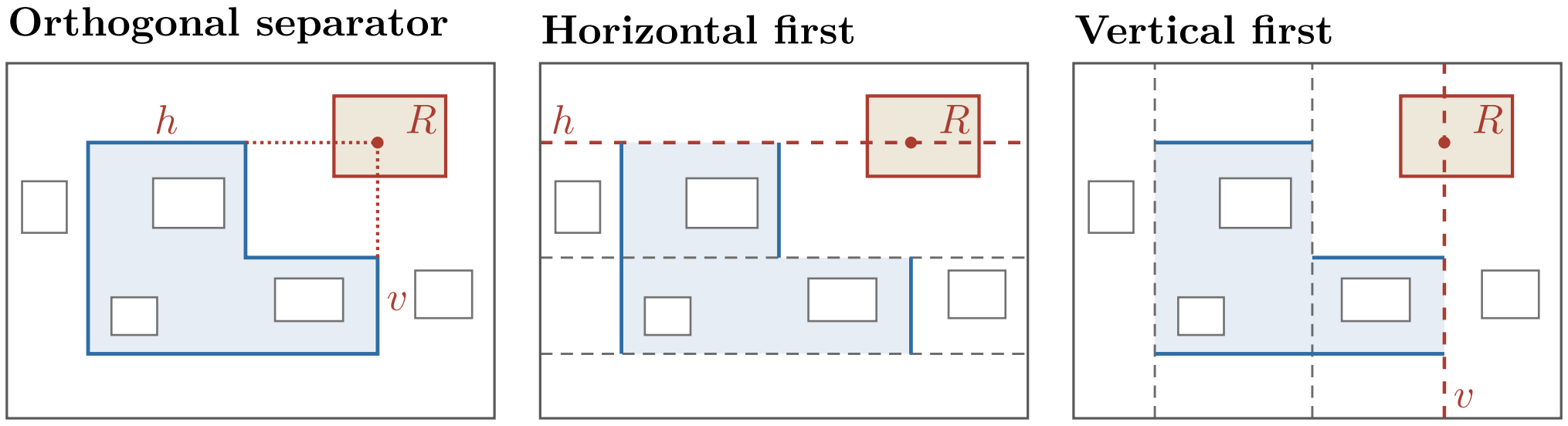
\captionof{figure}{Two guillotine implementations of one separator. Both can lose $R$ even
though it misses the blue boundary. If a horizontal cut $h$ and a vertical cut $v$ both
cross $R$, their supporting lines intersect inside $R$ (red dot).}
\label{fig:orders}
\end{minipage}\end{center}

A rectangle surviving the separator boundaries follows one path in the balanced recursion.
If it is cut in both implementations, its first cut in each must be a first-stage cut,
since second-stage cuts lie on separator edges. Its interior therefore contains the
intersection of a horizontal and a vertical supporting line from two nodes on its path.
These nodes may coincide.

\noindent\emph{Counting rectangles lost in both trees.} Charge $1/s$ to each rectangle at an internal node of size $s$.
Each node charges one unit. Along any rectangle's path the charges grow by a factor
of at least $3/2$, and the last is at most $1/k$. Thus a rectangle receives at most $3/k$,
and there are $O(m/k)$ internal nodes. Each has at most $L$ ancestors including itself.
Each such pair contributes $O(\ell^2)$ horizontal--vertical intersections, allowing either
node to supply the horizontal line. A point is interior to at most one packing rectangle.
Thus at most $O(mL\ell^2/k)$ additional rectangles are lost in both implementations.

Choose $d$ and then $C_0$ so that the boundary losses and the common losses together
are at most $\eta m$. This is possible because $L\ell^2/\eta=O((L/\eta)^9)$.
Between them the two guillotine trees retain at least $(1-\eta)m$ distinct rectangles.
The better tree retains at least half this many. Every final piece belongs to a leaf
of the balanced recursion and contains at most $k$ designated rectangles.

Finally work inside $Q_0$ and round each cut coordinate down to the closest input
coordinate on its axis. This monotone map fixes every input side. It preserves the
inequalities that place a designated rectangle in its leaf. Contract any cuts for
which a child collapses to zero area. Such a child contains no designated rectangle.
The resulting tree uses grid cuts available to the dynamic program.
\end{proof}

\subsection{Approximation ratio and running time}\label{sec:ratio}
\begin{proof}[Proof of Theorem~\ref{thm:main}]
Apply Lemma~\ref{l:certificate} to an optimum packing. Let $s_Q$ count its
designated rectangles in leaf $Q$ of the resulting tree $T$. They witness
$s_Q\le\min\{k,a(Q)\}$, even when $Q$ contains many more input rectangles.
By Lemma~\ref{l:stop}, $\Stop(Q)$ recovers at least $(1-\eta)s_Q$ rectangles there.
At an internal node the dynamic program tries the cut of $T$ and can take the union
of the two child solutions. Induction from the leaves gives
\[
 |\Solve(Q_0)|\ \ge\ \sum_{Q\text{ leaf of }T}|\Stop(Q)|
 \ \ge\ (1-\eta)\sum_{Q\text{ leaf of }T}s_Q
 \ \ge\ \frac{(1-\eta)^2}{2}\,\OPT
 \ =\ \frac{\OPT}{2+\varepsilon}.
\]
The last equality uses $\eta=1-\sqrt{2/(2+\varepsilon)}$. With at most $2n$ lines on each
axis, choosing two lines on each axis gives $O(n^4)$ states. Each state takes one
polynomial-time stopping call and compares $O(n)$ cut values, for $O(n^5)$ cut
comparisons overall. Following the saved choices recovers the independent set.
\end{proof}

\step{Dependence of the budget on accuracy}
For $0<\varepsilon\le1$, $\eta=\Theta(\varepsilon)$, so the direct separator proof gives
$k=O(((\log n)/\varepsilon)^9)$. A uniform bound of the form
$O(\operatorname{polylog}(n)/\varepsilon)$ is also available with one small-input case.
If $L<1/\eta$, apply Theorem~\ref{thm:aw} directly to $\mathcal R$ with
$\rho=\varepsilon/(2+\varepsilon)$. This retains at least $(1-\rho)\OPT=2\OPT/(2+\varepsilon)$
rectangles in $n^{O_\varepsilon(1)}$ time because $\log n=O(1/\eta)$.
Otherwise use the stated dynamic program. Now
$(L/\eta)^9\le L^{17}/\eta$, so every budget it uses is $O(L^{17}/\varepsilon)$.
For $\varepsilon>1$ one may run the algorithm with accuracy~$1$.

\subsection{Cubic leaf capacity for guillotine partitions}\label{sec:cubic-capacity}
We use a shallow rectangular tiling and a planar separator to reduce
the number of boundary coordinates at each recursive node.

\begin{theorem}[Weighted planar separator, Lipton and Tarjan
  {\cite[Theorem~4]{lt}}]\label{f:lt}
In a planar graph on $v$ vertices with nonnegative vertex weights of
total weight $W$, there is a set of $O(\sqrt v)$ vertices whose removal
leaves every connected component with weight at most $2W/3$.
\end{theorem}

\begin{lemma}[Cubic leaf capacity]\label{l:certificate-cubic}
Lemma~\ref{l:certificate} holds with $k=O_\eta((1+\log n)^3)$.
\end{lemma}

\begin{proof}
Let $m$ be the size of the packing under consideration, among the $n$ input rectangles. We work in a sheet containing it in its interior. By
coordinate normalization, we may assume that the input side
coordinates on each axis are distinct.

We set $L=1+\lceil\log_{3/2}n\rceil$ in this subsection only and take $r=\lceil c_1(L/\eta)^2\rceil$
and $k=\lceil c_2 Lr/\eta\rceil$, for sufficiently large absolute
constants $c_1,c_2$. We construct a tree of subpackings, stopping
whenever a node has at most $k$ rectangles.

\step{Balanced partition at a node}
At a node with $s>k$ rectangles, we apply Lemma~\ref{l:tiling} with
$D=\lceil s/r\rceil$. The tiling has $O(r)$ cells, each meeting
$O(s/r)$ rectangle interiors. We put one marker in each rectangle
interior, off the cell boundaries. The graph joining cells that share
a boundary interval is planar. We give each cell weight equal to its
number of markers and apply Theorem~\ref{f:lt}. Its separator has
$O(\sqrt r)$ cells.

We make one child for each separator cell and one for each component
of the remaining graph. Each component has at most $2s/3$ markers.
Each separator cell contains $O(s/r)$ markers, also at most $2s/3$ for
our choice of $r$. We discard the rectangles whose interiors meet the
boundary of a separator cell. Each discarded rectangle meets the
interior of one of these cells, so this costs $O(s/\sqrt r)$
rectangles. We assign each survivor to the child containing its marker.
Join the marker to any interior point of its rectangle by a path inside
the rectangle. For a point off the tiling boundaries, we may perturb
the path slightly to avoid tiling vertices. As it passes between cells
sharing an edge, it stays in the same child, since leaving that child would
cross a separator-cell boundary. Taking closures gives the same
containment for points on tiling boundaries.

\begin{center}
\begin{minipage}{\linewidth}\centering
\begin{fitfigure}
\begin{tikzpicture}[x=.97cm,y=.85cm,font=\small,
    sample/.style={draw=algblue,fill=algblue!24,line width=.68pt},
    other/.style={draw=black!57,line width=.55pt},
    wall/.style={draw=algblue!70,densely dashed,line width=.55pt},
    sepface/.style={fill=algtan!63},
    removed/.style={draw=algred,line width=.85pt}]
  \foreach \shift/\title/\stage in
    {0/{Sheet tiling}/0,8.1/{Separator cells}/1} {
    \begin{scope}[shift={(\shift,0)}]
      \node[anchor=south west,inner sep=0pt,font=\small\bfseries]
        at (0,3.87) {\title};
      \ifnum\stage=1
        \fill[sepface] (3.03,0) rectangle (4.17,3.72);
      \fi
      \foreach \xl/\yb/\xr/\yt in
        {1.05/2.17/2/3.01,3.03/1.57/4.17/2.51,5.38/1.73/6.35/2.7} {
        \draw[sample] (\xl,\yb) rectangle (\xr,\yt);
        \draw[wall] (\xl,0) -- (\xl,3.72) (\xr,0) -- (\xr,3.72);
        \draw[wall] (\xl,\yt) -- (\xr,\yt);
      }
      \ifnum\stage=1
        \draw[sample,fill=algtan!63] (3.03,1.57) rectangle (4.17,2.51);
      \fi
      \foreach \xl/\yb/\xr/\yt/\mx/\my in
        {.23/.45/.80/1.11/.53/.82,.48/1.42/1.57/1.81/.93/1.65,
         1.55/3.19/2.47/3.51/2.14/3.34,2.22/2.05/2.78/2.61/2.52/2.32,
         3.38/2.95/3.91/3.48/3.68/3.22,4.48/.71/5.66/1.32/4.97/1.01,
         6.04/.52/6.96/1.13/6.68/.89,4.52/2.49/5.17/3.05/4.92/2.83,
         6.14/3.13/6.99/3.50/6.56/3.32} {
        \draw[other] (\xl,\yb) rectangle (\xr,\yt);
        \fill[black!70] (\mx,\my) circle[radius=1.05pt];
      }
      \foreach \xx/\yy in {1.46/2.57,3.58/2.02,5.91/2.22}
        \fill[algblue] (\xx,\yy) circle[radius=1.3pt];

      \ifnum\stage=0
        \draw[other] (2.26,.65) rectangle (3.39,1.24);
        \fill[black!70] (2.91,.94) circle[radius=1.05pt];
      \else
        \draw[algred,line width=1.05pt] (3.03,0) -- (3.03,2.51);
        \draw[removed] (2.26,.65) rectangle (3.39,1.24);
        \fill[algred] (2.91,.94) circle[radius=1.3pt];
        \node[algred,anchor=south east,inner sep=1pt] at (2.95,1.25) {\(R\)};
      \fi
      \draw[black!68,line width=.68pt] (0,0) rectangle (7.35,3.72);
    \end{scope}
  }
  \draw[other] (1.02,-.52) rectangle (1.42,-.24);
  \node[anchor=west,inner sep=2pt] at (1.45,-.37) {Packing rectangle};
  \fill[sepface] (5.52,-.52) rectangle (5.92,-.24);
  \node[anchor=west,inner sep=2pt] at (5.95,-.37) {Separator cell};
  \draw[wall] (9.64,-.52) -- (9.64,-.24);
  \node[anchor=west,inner sep=2pt] at (9.72,-.37) {Cell boundary};
\end{tikzpicture}
\end{fitfigure}
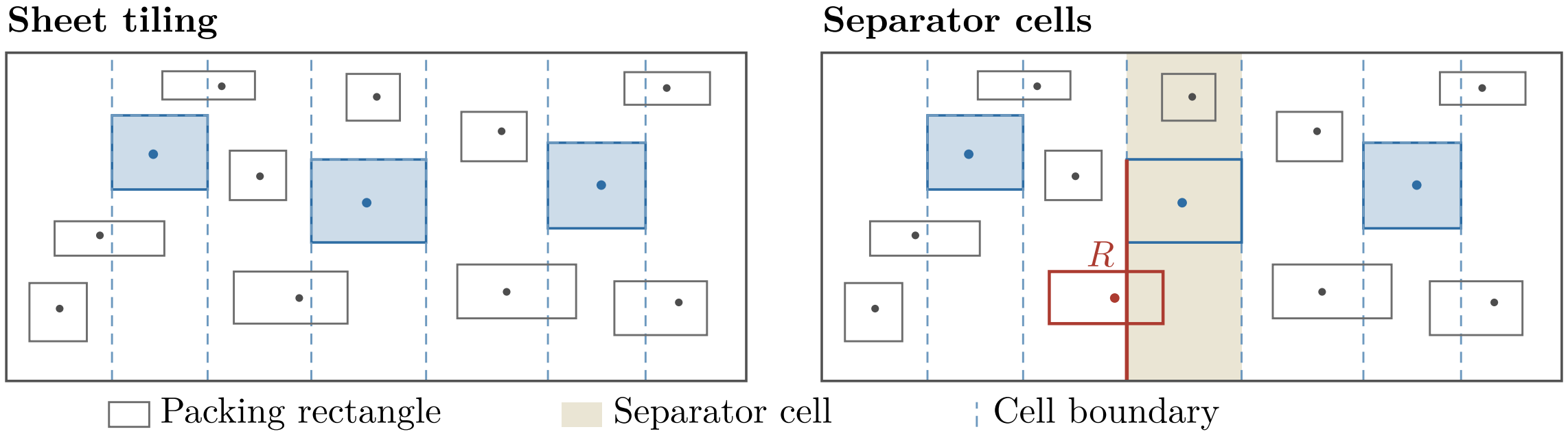
\fig{fig:separator-node}{A shallow tiling (left) and two separator cells in its middle column (right). Removing these cells from the face graph leaves two components. The red rectangle $R$ is discarded because its interior crosses a separator boundary. The markers supply the vertex weights.}
\end{minipage}
\end{center}

Figure~\ref{fig:separator-node} shows the partition at one node.
We repeat within each child using the same enclosing sheet for its
subpacking. Each path has at most $L$ internal nodes and the sum of
the subpacking sizes at any depth is at most $m$. The total loss to
separator boundaries is $O(mL/\sqrt r)$.

\step{Two implementations by guillotine cuts}
In the horizontal-first implementation, for every current piece
assigned to a node, we cut horizontally at the heights of the endpoints
of its separator sides. In each resulting strip, we cut along the
vertical separator sides that enter its interior. These sides span
the strip wherever they enter because their endpoints occur at strip
boundaries or beyond the piece. The resulting pieces have interiors
within individual separator cells or individual remaining components.
We send each piece to its corresponding child. The vertical-first
implementation performs the same construction with the axes exchanged.

A rectangle surviving the separator boundaries follows its unique
path in the subpacking tree for as long as it remains whole. If the
horizontal-first implementation cuts it, its first cut is horizontal.
If the vertical-first implementation cuts it, its first cut is vertical.
In each case the second-stage cuts follow actual boundary segments,
which miss the rectangle's interior. Thus a rectangle cut in both
implementations contains the intersection of the two supporting
lines in its interior. The two lines arise at nodes on the same path,
possibly at different nodes.

\begin{center}
\begin{minipage}{\linewidth}\centering
\begin{fitfigure}
\begin{tikzpicture}[x=1.08cm,y=.83cm,font=\small,
    sheet/.style={draw=black!65,line width=.65pt},
    face/.style={draw=algblue,fill=algblue!12,line width=.85pt},
    cut/.style={draw=algblue!65,densely dashed,line width=.55pt},
    loss cut/.style={draw=algred,dashed,line width=.85pt},
    packing box/.style={draw=algred,fill=algtan!65,line width=.85pt}]
  \foreach \shift/\orientation/\heading in
      {0/H/{Horizontal cuts first},7.22/V/{Vertical cuts first}} {
    \begin{scope}[shift={(\shift,0)}]
      \node[anchor=south west,font=\small\bfseries,inner sep=0pt]
        at (0,3.66) {\heading};
      \draw[face] (1,.62) rectangle (2.56,2.61);
      \draw[face] (3.05,.82) rectangle (4.62,1.49);
      \draw[packing box] (4.13,2.18) rectangle (5.18,3.08);
      \if\orientation H
        \foreach \height in {.62,.82,1.49}
          \draw[cut] (0,\height) -- (6.25,\height);
        \draw[loss cut] (0,2.61) -- (6.25,2.61);
        \node[anchor=east,text=algred,inner sep=2pt] at (0,2.61) {\(h\)};
      \else
        \foreach \cutx in {1,2.56,3.05}
          \draw[cut] (\cutx,0) -- (\cutx,3.48);
        \draw[loss cut] (4.62,0) -- (4.62,3.48);
        \node[anchor=south,text=algred,inner sep=1.5pt]
          at (4.62,3.48) {\(v\)};
      \fi
      \node[anchor=north east,inner sep=2pt,text=algred]
        at (5.18,3.08) {\(R\)};
      \fill[algred] (4.62,2.61) circle[radius=1.7pt];
      \draw[sheet] (0,0) rectangle (6.25,3.48);
    \end{scope}
  }
\end{tikzpicture}
\end{fitfigure}
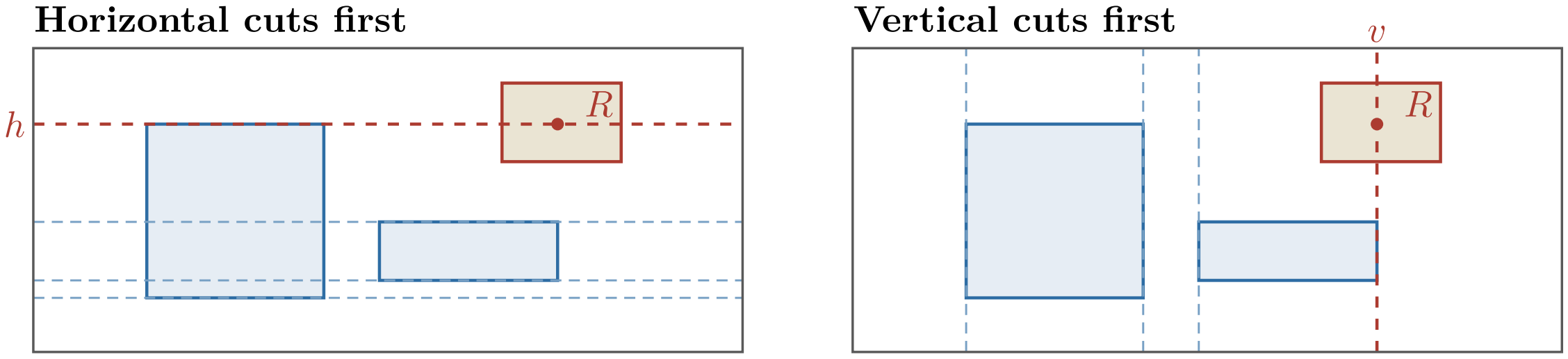
\fig{fig:paired-partitions}{The same separator cells appear in both implementations. Extending the horizontal line $h$ in one and the vertical line $v$ in the other cuts $R$ in both. Their crossing lies in the interior of $R$. The two lines may come from different nodes on its separator-tree path.}
\end{minipage}
\end{center}

In Figure~\ref{fig:paired-partitions}, the intersection of the
supporting lines lies in the interior of $R$.

\step{Counting rectangles cut in both implementations}
There are $O(m/k)$ internal nodes. We charge $1/s$ to
each of the $s$ rectangles at an internal node. Along any rectangle's
path the charges grow geometrically because sizes decrease by a factor
of at least $3/2$. The last charge is at most $1/k$, so the total
charge to one rectangle is $O(1/k)$.

There are therefore $O(mL/k)$ pairs of an internal node and an
ancestor, counting the node itself. The $O(\sqrt r)$ separator cells at each
node supply $O(\sqrt r)$ horizontal and $O(\sqrt r)$ vertical side coordinates.
A pair of nodes therefore supplies $O(r)$ possible
crossings of a horizontal line from one node and a vertical line from
the other, allowing both assignments of the axes. A crossing lies in
at most one packing interior. Hence the number of rectangles cut in
both implementations is $O(mLr/k)$.

The choices of $c_1,c_2$ make the total of the boundary losses and
the rectangles cut in both implementations at most $\eta m$. The
union of the two retained subpackings contains at least $(1-\eta)m$
rectangles. The tree with the larger retained subpacking therefore
keeps at least $(1-\eta)m/2$ rectangles. Each of its final pieces is
assigned to a leaf of the subpacking tree and so contains at most
$k$ designated rectangles. Restrict the tree to the input bounding
rectangle and round the cut coordinates to the grid as in
Lemma~\ref{l:certificate}. This preserves containment of the designated
rectangles in the surviving leaves.
\end{proof}

\section{Weighted rectangle packing}\label{sec:weighted}
Here $N$ denotes the input size and $\OPT$ the maximum packing weight.
\begin{theorem}\label{th:approx}
For every fixed $\varepsilon>0$ and every fixed bound on the ratio of
largest to smallest weight, a dynamic program on rectangular
states with horizontal and vertical guillotine cuts finds a packing
of weight at least $\OPT/(2+\varepsilon)$ in polynomial time.

\end{theorem}

In the weighted variant below, $k_Q=\min\{k,|\mathcal R_Q|\}$.
Keep the full packing returned
by the weighted stopping routine when comparing weights.

We use the same rectangular states and compare packings by total
weight. First, we can reduce the numerical range of the input
weights. For a nonempty input and $0<\gamma<1$, let $M$ be the largest weight, round down
in units of $\Delta=\gamma M/N$, and discard rectangles whose rounded
weight is zero. The surviving integer weights are at most $N/\gamma$.
Any packing loses at most $N\Delta\le\gamma\OPT$ in original units.
Lemma~\ref{l:weight-rounding} proves this reduction and shows that it
increases the weight ratio by at most a factor of two. To account for
rounding, use $\gamma=\varepsilon/(2(2+\varepsilon))$ and run the
algorithm below with accuracy parameter $\varepsilon'=\varepsilon/2$, as shown in
Section~\ref{sec:weight-rounding}.

\step{Bounded weight ratio}
Rescale the positive weights to lie in $[1,B]$, where $B$ is the largest surviving rounded weight
divided by the smallest. We use this ratio in the running-time test below. Set $\eta=1-\sqrt{2/(2+\varepsilon')}$
as in the unweighted algorithm with parameter $\varepsilon'$.
Choose $k$ from Lemma~\ref{l:certificate} with error
$\eta/B$. In $\Stop(Q)$ use $K=\lceil Bk_Q\rceil$ and
$\rho=\eta/(2B)$, save a heaviest replacement for each cell union, and
run the weighted scheme of Theorem~\ref{thm:aw} on the resulting
list with loss $\eta/2$.

For an optimum packing $\F$, the two cutting trees in the proof of
Lemma~\ref{l:certificate} together omit at most $(\eta/B)|\F|$
rectangles. Their omitted weight is at most $\eta|\F|\le\eta w(\F)$,
where $w$ denotes rescaled weight. The tree with the heavier
designated subpacking therefore keeps at least $(1-\eta)w(\F)/2$.
For each witness leaf, the stopping call recovers at least a
$1-\eta$ fraction of the designated weight. A successful sweep
returns weight at least $K$, which bounds the weight of any packing
of at most $k_Q$ rectangles. Otherwise, for a benchmark packing $I$
of at most $k_Q$ rectangles of $\mathcal R_Q$, the grouping statement of Theorem~\ref{thm:gkw}  drops weight at
most $B\rho|I|\le(\eta/2)w(I)$. The heaviest replacements preserve the
remaining weight, and the approximation on the reduced list gives
weight at least $(1-\eta/2)^2w(I)$${}\ge(1-\eta)w(I)$. The same
grid rounding and induction as in Lemma~\ref{l:certificate} and the proof of Theorem~\ref{thm:main} give a
$(2+\varepsilon')$-approximation on the rounded instance. The rounding
budget yields a $(2+\varepsilon)$-approximation for the original weights.

For fixed $B$, the budget $k$ is polylogarithmic and
$c=O((B/\eta)^8)$ is constant. Thus building the reduced list and
running the scheme on it take polynomial time. More generally, for
$B\le1+\log N$ the same procedure takes quasipolynomial time, since
$k=O((B(1+\log N)/\eta)^9)$ and $c$ are both polylogarithmic and the
enumeration takes $N^{O(c)}K^{O(c)}$ time per state.

\step{Arbitrary weights}
For arbitrary weights we obtain no polynomial-time bound. Running
  the weighted Adamaszek--Wiese scheme once on the
entire rounded instance gives a $(1+\varepsilon')$-approximation
 and hence a $(1+\varepsilon)$-approximation for the original weights
after rounding, in quasipolynomial time.

\subsection{Scaling and rounding weights}\label{sec:weight-rounding}
We bound the integer weights by choosing a rounding unit based on the
heaviest rectangle. The total error of a packing is then small even
if it uses all the input rectangles.

\begin{lemma}[Weight rounding]\label{l:weight-rounding}
For a nonempty instance of $N$ positively weighted rectangles and
$0<\gamma<1$, there is a scaling unit $\Delta>0$ and a rounded
instance whose weights are integers in $1,\ldots,\lfloor N/\gamma\rfloor$.
If $\OPT$ and $\widehat{\OPT}$ are the original and rounded optimum
weights, respectively, then $\Delta\widehat{\OPT}\ge(1-\gamma)\OPT$.
Any packing of rounded weight $\widehat w(P)$ has original weight
at least $\Delta\widehat w(P)$. The weight ratio of the rounded
instance is at most twice the original ratio.
\end{lemma}

We round down so that rounded weights give lower bounds on the
original weights, and charge the rounding loss to the original optimum.

\begin{proof}
Let $M$ be the largest original weight and set $\Delta=\gamma M/N$.
Replace each weight $w(R)$ by
$\widehat w(R)=\lfloor w(R)/\Delta\rfloor$ and discard the rectangles
of rounded weight zero. The largest rounded weight is at most
$\lfloor N/\gamma\rfloor$. Rounding down gives
$w(P)\ge\Delta\widehat w(P)$ for every packing of the surviving
rectangles. Applied to an original optimum packing, the total
rounding loss, including discarded rectangles, is at most
$N\Delta=\gamma M\le\gamma\OPT$, because a heaviest rectangle is itself
a packing. This proves the bound on $\widehat{\OPT}$. For each
surviving rectangle,
$w(R)/(2\Delta)\le\widehat w(R)\le w(R)/\Delta$, so the rounded
weight ratio is at most twice the original ratio.
\end{proof}

An $\alpha$-approximation on the rounded instance therefore returns
original weight at least $(1-\gamma)\OPT/\alpha$. To obtain the
factors in Theorem~\ref{th:approx} and in the remark on arbitrary weights with final parameter
$\varepsilon>0$, take $\gamma=\varepsilon/(2(2+\varepsilon))$ and run
the dynamic program with parameter $\varepsilon/2$. For either
$a=1$ or $a=2$,
\[
\frac{1-\gamma}{a+\varepsilon/2}\ge\frac{1}{a+\varepsilon}.
\]
The integer weight bound in this application is
$O(N/\varepsilon)$ for $0<\varepsilon\le1$.

\section*{AI Statement}
We used ChatGPT to explore and develop proof simplifications, including the
nested-block upper-bound construction and the shallow-cell analysis of the
approximation algorithm. We also used it to help edit and typeset the manuscript.
\section*{Acknowledgments}
Rishikesh Gajjala thanks Madhusudhan Reddy Pittu for early discussions about a potential-function approach to the constant-fraction conjecture for guillotine separation of axis-parallel rectangles.

\bibliographystyle{plainurl}
\bibliography{refs}

\end{document}